\documentclass[11pt,a4paper]{article}
\usepackage{amsmath,amssymb,amsfonts,amsthm}
\usepackage{bm}
\usepackage{geometry}
\usepackage{hyperref}
\usepackage{graphicx}
\usepackage{subcaption} 
\usepackage{authblk}
\usepackage{color}

\title{\textbf{Nonlocal symmetries of spectral functions, $N$-fold finite transformations and exact solutions for the Sawada--Kotera equation}}

\author{Xiazhi Hao\thanks{Corresponding author. Email: haoxiazhi@zjut.edu.cn}}
\author{Mingxia Ji}

\affil{\small\textit{School of Mathematical Sciences, Zhejiang University of Technology, Hangzhou, 310014, China}}

\date{}

\begin{document}

\maketitle

\begin{abstract}
	Nonlocal symmetries of the fifth-order Sawada--Kotera equation are constructed from its third-order Lax pair and adjoint Lax pair under a bilinear spectral constraint. By introducing auxiliary potentials and pairwise bilinear spectral invariants, the infinitesimal variations generated by $N$ distinct pairs of spectral and adjoint spectral functions are closed into a prolonged Lie symmetry system. Integrating the resulting coupled matrix Riccati equations with respect to the group parameter yields explicit $N$-fold finite transformations for both the Sawada--Kotera potential and the Lax eigenfunctions, expressed in terms of the square root of the determinant of a $2N \times 2N$ block matrix. Applied to the zero seed solution, these transformations generate trigonometric periodic waves, $N$-soliton solutions, and globally regular breathers. Applied to a single-soliton seed via the simultaneously transformed eigenfunctions, the two-fold transformation yields nonsingular composite solutions describing elastic soliton-breather collisions and interactions between a soliton and a broad breathing wave packet.
	
	\vspace{0.5em}
\end{abstract}

\section{Introduction}

The fifth-order Sawada--Kotera (SK) equation \cite{Sawada1974,Caudrey1976},
\begin{equation}\label{eq:SK}
u_t = u_{xxxxx} + 5uu_{xxx} + 5u_xu_{xx} + 5u^2u_x,
\end{equation}
is a canonical integrable model in $(1+1)$ dimensions that differs fundamentally in spectral structure from the fifth-order Korteweg--de Vries (KdV) equation. Whereas the fifth-order KdV flow belongs to the standard KdV hierarchy associated with a second-order Schr\"{o}dinger operator, the SK equation is governed by a third-order linear spectral problem \cite{Satsuma1977,Fordy1980,Kaup1980}. Because of this third-order Lax structure, the bilinear form, B\"{a}cklund transformation, recursion operator, and dressing formulation of the SK equation exhibit distinct algebraic features, such as the characteristic cubic spectral denominators in soliton phase shifts \cite{Aiyer1986,Lou1993,Parker2001}.

For integrable evolution equations, classical Lie point symmetries only capture a finite-dimensional subgroup of the full solution manifold \cite{Bluman2010}. A much broader class of transformations arises from nonlocal symmetries constructed via B\"{a}cklund pseudopotentials or Lax eigenfunctions \cite{Galas1992,Guthrie1994,rbib15,ebib1}. Because nonlocal symmetry characteristics depend explicitly on spectral functions or integral variables, their infinitesimal generators cannot be integrated directly on the original jet space $(x,t,u)$ via Lie's first theorem. To construct finite symmetry transformations, one must prolong the evolutionary vector field to an extended space by introducing suitable auxiliary potentials so that the prolonged infinitesimal variations close into a Lie algebra \cite{Lou2012}. Integrating the resulting autonomous initial value problem with respect to the group parameter $\epsilon$ then yields explicit finite transformations that act simultaneously on the potential and the spectral functions.

Extending this nonlocal symmetry localization method \cite{Gao2013,Xia2020} to the SK equation involves two technical difficulties rooted in its third-order spectral problem. First, the spatial Lax operator $\partial_x^3 + u\partial_x - \lambda$ is not self-adjoint, so constructing a symmetry characteristic requires pairing the spectral function $\psi$ with the adjoint spectral function $\phi$ of the conjugate operator $\partial_x^3 + u\partial_x + \lambda$ under a bilinear spectral constraint. Second, when $N$ ($N \ge 2$) distinct spectral modes are superposed, the linearized third-order Lax equations acquire off-diagonal coupling terms proportional to $f_{j,xx}\psi_{i,x}$ and $f_{j,xx}\phi_{i,x}$ ($i \neq j$). Unlike second-order spectral problems, these cross-coupling terms cannot be closed in terms of the diagonal auxiliary potentials $f_i$ alone.

These difficulties lead to two direct questions: how to close the prolonged infinitesimal variations for multiple pairs of third-order Lax and adjoint Lax eigenfunctions without introducing unintegrated nonlocal variables, and how to integrate the resulting multi-component prolonged flow to obtain explicit $N$-fold finite transformations. The aim of this paper is to address both questions for the SK equation and to apply the resulting finite transformations to construct exact multi-wave and composite wave solutions on both zero and nonzero backgrounds.

The paper is organized as follows. In Section~\ref{sec2}, we construct the nonlocal symmetry from a single pair of spectral and adjoint spectral functions, close the prolonged algebra, and derive the one-fold finite transformation. Section~\ref{sec3} investigates the nonlinear superposition of two spectral modes by introducing bilinear cross-coupling invariants to close and integrate the two-fold prolonged system. Section~\ref{sec4} generalizes this formulation to $N$-fold nonlocal symmetries and derives the $N$-fold finite transformations for the potential and spectral functions. In Section~\ref{sec5}, we apply the finite transformations to generate solitons, periodic waves, and breathers from the zero seed solution, and further construct nonsingular soliton-breather and soliton-broad breathing wave packet interaction solutions from a single-soliton seed. Section~\ref{sec6} establishes the Bianchi permutability theorem via block-matrix factorization and compares our formulation with classical Darboux and Hirota methods. Section~\ref{sec7} concludes the paper.

\section{Nonlocal Symmetry Localization and One-fold Finite Transformation}\label{sec2}

The integrability of the fifth-order SK equation~\eqref{eq:SK} is guaranteed by its third-order Lax pair and the corresponding adjoint Lax pair. Specifically, let $\psi(x,t)$ and $\phi(x,t)$ be the spectral function and adjoint spectral function associated with a nonzero constant spectral parameter $\lambda$, satisfying the linear spectral problems \cite{Lou1997}
\begin{align}
&\psi_{xxx} + u\psi_x - \lambda\psi = 0, \label{eq:1Lax_psi_x} \\
&\psi_t = -6\lambda u\psi + (u^2 - u_{xx})\psi_x + 3u_x\psi_{xx} - 9\lambda\psi_{xx}, \label{eq:1Lax_psi_t}
\end{align}
and the adjoint linear spectral problems
\begin{align}
&\phi_{xxx} + u\phi_x + \lambda\phi = 0, \label{eq:1Lax_phi_x} \\
&\phi_t = 6\lambda u\phi + (u^2 - u_{xx})\phi_x + 3u_x\phi_{xx} + 9\lambda\phi_{xx}. \label{eq:1Lax_phi_t}
\end{align}
The compatibility conditions $\psi_{xxx,t} = \psi_{t,xxx}$ and $\phi_{xxx,t} = \phi_{t,xxx}$ both yield the SK equation \eqref{eq:SK}. Multiplying equation \eqref{eq:1Lax_psi_x} by $\phi_x$ and subtracting equation \eqref{eq:1Lax_phi_x} multiplied by $\psi_x$, one obtains the exact spatial derivative relation $\partial_x(\psi_{xx}\phi_x - \psi_x\phi_{xx} - \lambda\psi\phi) = 0$. Setting the integration function of $t$ to zero, we impose the bilinear spectral constraint
\begin{equation}
\psi_{xx}\phi_x - \psi_x\phi_{xx} - \lambda\psi\phi = 0,
\label{eq:1constraint}
\end{equation}
which is invariant under the temporal evolutions \eqref{eq:1Lax_psi_t} and \eqref{eq:1Lax_phi_t}.

To construct a nonlocal symmetry for the SK equation \eqref{eq:SK} from a single pair of spectral functions $(\psi, \phi)$, we introduce an auxiliary potential $f(x,t)$ defined by the compatible first-order Pfaffian system
\begin{equation}
\begin{aligned}
f_x &= \psi\phi_x - \psi_x\phi, \\
f_t &= 3u_x f_{xx} + (u^2 - u_{xx})f_x + 6u(\phi_x\psi_{xx} - \phi_{xx}\psi_x) + 3\lambda(4u\psi\phi - 12\psi_x\phi_x + 9\psi\phi_{xx} + 9\phi\psi_{xx}),
\end{aligned}
\label{eq:f_xt}
\end{equation}
where the compatibility condition $f_{xt} = f_{tx}$ holds identically modulo equations \eqref{eq:1Lax_psi_x}--\eqref{eq:1Lax_phi_t}. Differentiating the spatial part of equation \eqref{eq:f_xt} with respect to $x$ gives $f_{xx} = \psi\phi_{xx} - \psi_{xx}\phi$. Introducing the bilinear combination
\begin{equation*}
\sigma_u = c f_{xx} = c(\psi\phi_{xx} - \psi_{xx}\phi),
\end{equation*}
where $c$ is an arbitrary nonzero constant, and recalling the Fr\'{e}chet derivative operator of the SK equation~\eqref{eq:SK}
\begin{equation*}
F'[h] = \partial_x^5 h + 5u\partial_x^3 h + 5u_x\partial_x^2 h + 5(u_{xx} + u^2)\partial_x h + (5u_{xxx} + 10uu_x)h, 
\end{equation*}
one can verify that $\sigma_u$ satisfies the linearized SK equation
\begin{equation}
\sigma_{u,t} = F'[\sigma_u], \label{eq:lin_SK}
\end{equation}
and hence defines a nonlocal symmetry characteristic of the SK equation~\eqref{eq:SK}.

Because $\sigma_u$ depends explicitly on the spectral functions $\psi$ and $\phi$, the Lie group flow cannot be integrated on the space of $(x, t, u)$ alone. To close the prolonged symmetry algebra on the extended space $(x, t, u, \psi, \phi, f)$, we determine the infinitesimal variations $\sigma_\psi$, $\sigma_\phi$, and $\sigma_f$. Substituting $\sigma_u = c f_{xx}$ into the linearized spatial spectral equations \eqref{eq:1Lax_psi_x} and \eqref{eq:1Lax_phi_x} yields the inhomogeneous third-order differential equations
\begin{equation}
(\partial_x^3 + u\partial_x - \lambda)\sigma_\psi = -c f_{xx}\psi_x, \qquad
(\partial_x^3 + u\partial_x + \lambda)\sigma_\phi = -c f_{xx}\phi_x.
\label{eq:1lin_Lax}
\end{equation}
Using equations \eqref{eq:1Lax_psi_x}, \eqref{eq:1Lax_phi_x}, and the bilinear constraint \eqref{eq:1constraint}, direct differentiation shows that
\begin{equation*}
(\partial_x^3 + u\partial_x - \lambda)\left(-\frac{1}{6}f\psi\right) = -f_{xx}\psi_x, \qquad
(\partial_x^3 + u\partial_x + \lambda)\left(-\frac{1}{6}f\phi\right) = -f_{xx}\phi_x.
\end{equation*}
Thus, equation \eqref{eq:1lin_Lax} admits the explicit algebraic solutions $\sigma_\psi = -\frac{c}{6}f\psi$ and $\sigma_\phi = -\frac{c}{6}f\phi$, which also satisfy the linearized temporal spectral equations \eqref{eq:1Lax_psi_t} and \eqref{eq:1Lax_phi_t}. Substituting $\sigma_\psi$ and $\sigma_\phi$ into the linearized relation $\sigma_{f,x} = \sigma_\psi\phi_x + \psi\sigma_{\phi,x} - \sigma_{\psi,x}\phi - \psi_x\sigma_\phi$ yields the exact derivative $\sigma_{f,x} = -\frac{c}{3}f f_x = \partial_x\big(-\frac{c}{6}f^2\big)$. Integrating with respect to $x$ and setting the integration constant to zero, we arrive at the closed infinitesimal variations for the prolonged system \cite{21tmph}
\begin{equation*}
\sigma_u = c f_{xx}, \qquad
\sigma_\psi = -\frac{c}{6}f\psi, \qquad
\sigma_\phi = -\frac{c}{6}f\phi, \qquad
\sigma_f = -\frac{c}{6}f^2,
\end{equation*}
with the corresponding evolutionary vector field given by
\begin{equation*}
V = c(\psi\phi_{xx} - \psi_{xx}\phi)\frac{\partial}{\partial u} - \frac{c}{6}f\psi\frac{\partial}{\partial\psi} - \frac{c}{6}f\phi\frac{\partial}{\partial\phi} - \frac{c}{6}f^2\frac{\partial}{\partial f}.
\end{equation*}

To construct the one-fold finite symmetry transformation generated by the vector field $V$, we formulate the initial value problem with respect to the group parameter $\epsilon$
\begin{equation}
\frac{dU(\epsilon)}{d\epsilon} = c F_{xx}(\epsilon), \quad
\frac{d\Psi(\epsilon)}{d\epsilon} = -\frac{c}{6}F(\epsilon)\Psi(\epsilon), \quad
\frac{d\Phi(\epsilon)}{d\epsilon} = -\frac{c}{6}F(\epsilon)\Phi(\epsilon), \quad
\frac{dF(\epsilon)}{d\epsilon} = -\frac{c}{6}F^2(\epsilon),
\label{eq:1ODE_sys}
\end{equation}
subject to the initial conditions $\big(U(0), \Psi(0), \Phi(0), F(0)\big) = (u, \psi, \phi, f)$. Introducing the fundamental tau-function $\Delta(\epsilon)$ via the logarithmic derivative transformation
\begin{equation}
F(\epsilon) = 6\frac{\partial \ln \Delta(\epsilon)}{\partial(c\epsilon)}, \qquad \Delta(0) = 1,
\label{eq:1F_log}
\end{equation}
the Riccati equation for $F(\epsilon)$ in equation \eqref{eq:1ODE_sys} is immediately linearized, yielding the first-order polynomial in $\epsilon$
\begin{equation}
\Delta(\epsilon) = 1 + \frac{c\epsilon}{6}f.
\label{eq:Delta_1fold}
\end{equation}
Substituting equation \eqref{eq:Delta_1fold} into equation \eqref{eq:1F_log} and integrating the remaining equations in equation \eqref{eq:1ODE_sys} over $[0, \epsilon]$, we obtain the explicit one-fold finite transformation for the prolonged system
\begin{equation}
F(\epsilon) = \frac{f}{\Delta(\epsilon)}, \quad
\Psi(\epsilon) = \frac{\psi}{\Delta(\epsilon)}, \quad
\Phi(\epsilon) = \frac{\phi}{\Delta(\epsilon)}, \quad
U(\epsilon) = u + 6\frac{\partial^2}{\partial x^2}\ln\Delta(\epsilon).
\label{eq:1fold_transform}
\end{equation}
Thus, starting from any seed solution $u$ of the SK equation \eqref{eq:SK} and the corresponding Lax eigenfunctions $(\psi, \phi)$, equation \eqref{eq:1fold_transform} generates a one-parameter family of exact solutions $U(\epsilon)$.

\section{Nonlocal Symmetry Superposition and Two-fold Finite Transformation}\label{sec3}

To investigate the nonlinear superposition of nonlocal symmetries and construct multi-soliton or composite wave solutions, we extend the localization procedure from a single spectral parameter to two distinct spectral parameters. Let $\lambda_1$ and $\lambda_2$ ($\lambda_1 \neq \pm \lambda_2$) be two nonzero constant spectral parameters. For $i = 1, 2$, the corresponding spectral functions $\psi_i(x,t)$ and adjoint spectral functions $\phi_i(x,t)$ satisfy the third-order Lax pairs and adjoint Lax pairs associated with the SK equation \eqref{eq:SK}
\begin{align}
&\psi_{i,xxx} + u\psi_{i,x} - \lambda_i\psi_i = 0, \label{eq:2Lax_psi_x} \\
&\psi_{i,t} = -6\lambda_i u\psi_i + (u^2 - u_{xx})\psi_{i,x} + 3u_x\psi_{i,xx} - 9\lambda_i\psi_{i,xx}, \label{eq:2Lax_psi_t} \\
&\phi_{i,xxx} + u\phi_{i,x} + \lambda_i\phi_i = 0, \label{eq:2Lax_phi_x} \\
&\phi_{i,t} = 6\lambda_i u\phi_i + (u^2 - u_{xx})\phi_{i,x} + 3u_x\phi_{i,xx} + 9\lambda_i\phi_{i,xx}, \label{eq:2Lax_phi_t}
\end{align}
subject to the bilinear spectral constraints $\psi_{i,xx}\phi_{i,x} - \psi_{i,x}\phi_{i,xx} - \lambda_i\psi_i\phi_i = 0$. 

Following the single-component construction, we introduce two auxiliary potentials $f_1(x,t)$ and $f_2(x,t)$ whose spatial derivatives are defined by the Wronskian relations
\begin{equation}
f_{i,x} = \psi_i\phi_{i,x} - \psi_{i,x}\phi_i, \qquad i = 1, 2,
\label{eq:fi_x}
\end{equation}
and whose temporal evolutions are governed by equation \eqref{eq:f_xt} with $(\psi, \phi, \lambda)$ replaced by $(\psi_i, \phi_i, \lambda_i)$. Differentiating equation \eqref{eq:fi_x} with respect to $x$ gives
\begin{equation*}
f_{i,xx} = \psi_i\phi_{i,xx} - \psi_{i,xx}\phi_i, \qquad i = 1, 2.
\end{equation*}
Since the linearized SK equation \eqref{eq:lin_SK} is linear and homogeneous, any linear combination of symmetry characteristics remains a valid symmetry characteristic. Thus, the combined infinitesimal variation for the potential $u$ generated by the two sets of spectral functions takes the form
\begin{equation}
\sigma_u = c_1 f_{1,xx} + c_2 f_{2,xx},
\label{eq:2sigma_u}
\end{equation}
where $c_1$ and $c_2$ are arbitrary constants.

To close the prolonged symmetry algebra, we need to determine the infinitesimal variations $\sigma_{\psi_i}$, $\sigma_{\phi_i}$, and $\sigma_{f_i}$ ($i = 1, 2$). Substituting $\sigma_u$ from equation \eqref{eq:2sigma_u} into the linearized equations of the spatial spectral problems \eqref{eq:2Lax_psi_x} and \eqref{eq:2Lax_phi_x}, we obtain the inhomogeneous third-order differential equations
\begin{align}
(\partial_x^3 + u\partial_x - \lambda_i)\sigma_{\psi_i} &= -\sigma_u \psi_{i,x} = -(c_1 f_{1,xx} + c_2 f_{2,xx})\psi_{i,x}, \label{eq:lin_eta} \\
(\partial_x^3 + u\partial_x + \lambda_i)\sigma_{\phi_i} &= -\sigma_u \phi_{i,x} = -(c_1 f_{1,xx} + c_2 f_{2,xx})\phi_{i,x}. \label{eq:lin_chi}
\end{align}
Because the right-hand sides of equations \eqref{eq:lin_eta} and \eqref{eq:lin_chi} contain both $f_{1,xx}$ and $f_{2,xx}$, the variations $\sigma_{\psi_i}$ and $\sigma_{\phi_i}$ naturally decompose into diagonal self-interaction terms and off-diagonal cross-coupling terms between the two spectral parameters $\lambda_1$ and $\lambda_2$.

To express the off-diagonal coupling terms in closed form without unresolved integrals, we introduce four bilinear spectral invariants $A, B, C$, and $D$
\begin{align}
A &= \frac{2\psi_{1,xx}\psi_{2,x} - 2\psi_{1,x}\psi_{2,xx} - (\lambda_1 - \lambda_2)\psi_1\psi_2}{\lambda_1 + \lambda_2}, \label{eq:def_A} \\
B &= \frac{2\psi_{1,xx}\phi_{2,x} - 2\psi_{1,x}\phi_{2,xx} - (\lambda_1 + \lambda_2)\psi_1\phi_2}{\lambda_1 - \lambda_2}, \label{eq:def_B} \\
C &= \frac{2\phi_{1,xx}\psi_{2,x} - 2\phi_{1,x}\psi_{2,xx} + (\lambda_1 + \lambda_2)\phi_1\psi_2}{\lambda_2 - \lambda_1}, \label{eq:def_C} \\
D &= \frac{2\phi_{1,xx}\phi_{2,x} - 2\phi_{1,x}\phi_{2,xx} + (\lambda_1 - \lambda_2)\phi_1\phi_2}{-\lambda_1 - \lambda_2}, \label{eq:def_D}
\end{align}
where $\lambda_1 \pm \lambda_2 \neq 0$ is assumed. Using the spatial Lax equations \eqref{eq:2Lax_psi_x} and \eqref{eq:2Lax_phi_x} together with the bilinear spectral constraints, one can verify by direct differentiation that the diagonal terms satisfy
\begin{align}
(\partial_x^3 + u\partial_x - \lambda_i)\left(-\frac{1}{6}f_i\psi_i\right) &= -f_{i,xx}\psi_{i,x}, \label{eq:diag_id1} \\
(\partial_x^3 + u\partial_x + \lambda_i)\left(-\frac{1}{6}f_i\phi_i\right) &= -f_{i,xx}\phi_{i,x}, \label{eq:diag_id2}
\end{align}
while the off-diagonal combinations of $A, B, C, D$ satisfy the operator identities
\begin{align}
(\partial_x^3 + u\partial_x - \lambda_1)\left(\frac{\phi_2 A - \psi_2 B}{6}\right) &= -f_{2,xx}\psi_{1,x}, \label{eq:cross_id1} \\
(\partial_x^3 + u\partial_x - \lambda_2)\left(-\frac{\phi_1 A - \psi_1 C}{6}\right) &= -f_{1,xx}\psi_{2,x}, \label{eq:cross_id2} \\
(\partial_x^3 + u\partial_x + \lambda_1)\left(\frac{\phi_2 C - \psi_2 D}{6}\right) &= -f_{2,xx}\phi_{1,x}, \label{eq:cross_id3} \\
(\partial_x^3 + u\partial_x + \lambda_2)\left(-\frac{\phi_1 B - \psi_1 D}{6}\right) &= -f_{1,xx}\phi_{2,x}. \label{eq:cross_id4}
\end{align}
Combining the diagonal identities \eqref{eq:diag_id1}--\eqref{eq:diag_id2} with the cross-coupling identities \eqref{eq:cross_id1}--\eqref{eq:cross_id4}, we obtain the explicit algebraic solutions to the linearized spatial Lax equations \eqref{eq:lin_eta}--\eqref{eq:lin_chi}
\begin{align}
\sigma_{\psi_1} &= -\frac{c_1}{6}f_1\psi_1 + \frac{c_2}{6}(\phi_2 A - \psi_2 B), \label{eq:sigma_psi1} \\
\sigma_{\psi_2} &= -\frac{c_2}{6}f_2\psi_2 - \frac{c_1}{6}(\phi_1 A - \psi_1 C), \label{eq:sigma_psi2} \\
\sigma_{\phi_1} &= -\frac{c_1}{6}f_1\phi_1 + \frac{c_2}{6}(\phi_2 C - \psi_2 D), \label{eq:sigma_phi1} \\
\sigma_{\phi_2} &= -\frac{c_2}{6}f_2\phi_2 - \frac{c_1}{6}(\phi_1 B - \psi_1 D). \label{eq:sigma_phi2}
\end{align}
Furthermore, substituting equations \eqref{eq:2sigma_u} and \eqref{eq:sigma_psi1}--\eqref{eq:sigma_phi2} into the linearized temporal Lax equations and eliminating higher-order spatial derivatives via equations \eqref{eq:2Lax_psi_x}--\eqref{eq:2Lax_phi_t}, one confirms that the temporal compatibility conditions are identically satisfied.

Next, we determine the variations $\sigma_{f_1}$ and $\sigma_{f_2}$ of the auxiliary potentials. Linearizing the spatial definition \eqref{eq:fi_x} gives
\begin{equation}
\sigma_{f_i,x} = \sigma_{\psi_i}\phi_{i,x} + \psi_i\sigma_{\phi_i,x} - \sigma_{\psi_i,x}\phi_i - \psi_{i,x}\sigma_{\phi_i}, \qquad i = 1, 2.
\label{eq:sigma_fi_x}
\end{equation}
Substituting the variations \eqref{eq:sigma_psi1}--\eqref{eq:sigma_phi2} into equation \eqref{eq:sigma_fi_x} and simplifying the resulting expressions by means of equations \eqref{eq:2Lax_psi_x}, \eqref{eq:2Lax_phi_x}, and \eqref{eq:def_A}--\eqref{eq:def_D}, we find that the right-hand sides are exact $x$-derivatives
\begin{align}
\sigma_{f_1,x} &= -\frac{c_1}{3}f_1 f_{1,x} - \frac{c_2}{6}\partial_x(AD - BC), \label{eq:sigma_f1_x} \\
\sigma_{f_2,x} &= -\frac{c_2}{3}f_2 f_{2,x} - \frac{c_1}{6}\partial_x(AD - BC). \label{eq:sigma_f2_x}
\end{align}
Integrating equations \eqref{eq:sigma_f1_x}--\eqref{eq:sigma_f2_x} with respect to $x$ and setting the integration constants to zero, we arrive at the closed variations for $f_1$ and $f_2$
\begin{align*}
\sigma_{f_1} &= -\frac{c_1}{6}f_1^2 - \frac{c_2}{6}(AD - BC),  \\
\sigma_{f_2} &= -\frac{c_2}{6}f_2^2 - \frac{c_1}{6}(AD - BC). 
\end{align*}

To integrate the prolonged Lie group flow generated by the two sets of Lax pairs, it is convenient to organize the four cross-coupling invariants into a $2 \times 2$ interaction matrix $W$
\begin{equation*}
W = \begin{pmatrix} D & B \\ C & A \end{pmatrix}, \qquad \det(W) = AD - BC.
\end{equation*}
By computing the Lie variations of the entries $A, B, C, D$ defined in equations \eqref{eq:def_A}--\eqref{eq:def_D} along the prolonged flow \eqref{eq:sigma_psi1}--\eqref{eq:sigma_phi2}, one finds that the evolution of the interaction matrix $W(\epsilon)$ with respect to the group parameter $\epsilon$ obeys a remarkably simple linear-like matrix ODE coupled with the evolved auxiliary potentials $F_1(\epsilon)$ and $F_2(\epsilon)$
\begin{equation}
\frac{dW(\epsilon)}{d\epsilon} = -\left(\frac{c_1}{6}F_1(\epsilon) + \frac{c_2}{6}F_2(\epsilon)\right)W(\epsilon),
\label{eq:dW_depsilon}
\end{equation}
while $F_1(\epsilon)$ and $F_2(\epsilon)$ satisfy the coupled Riccati equations
\begin{equation}
\frac{dF_1(\epsilon)}{d\epsilon} = -\frac{c_1}{6}F_1^2(\epsilon) - \frac{c_2}{6}\det\big(W(\epsilon)\big), \qquad
\frac{dF_2(\epsilon)}{d\epsilon} = -\frac{c_2}{6}F_2^2(\epsilon) - \frac{c_1}{6}\det\big(W(\epsilon)\big),
\label{eq:df12_depsilon}
\end{equation}
subject to the initial conditions $\big(F_1(0), F_2(0), W(0)\big) = (f_1, f_2, W)$. From equation \eqref{eq:dW_depsilon}, the determinant $\det(W(\epsilon))$ satisfies
\[
\frac{d}{d\epsilon}\det\big(W(\epsilon)\big) = -2\left(\frac{c_1}{6}F_1(\epsilon) + \frac{c_2}{6}F_2(\epsilon)\right)\det\big(W(\epsilon)\big).
\]
Consequently, equations \eqref{eq:dW_depsilon} and \eqref{eq:df12_depsilon} form a completely closed three-variable autonomous system of first-order ODEs for $F_1(\epsilon)$, $F_2(\epsilon)$, and $\det(W(\epsilon))$.

To solve the nonlinear initial value problem \eqref{eq:dW_depsilon}--\eqref{eq:df12_depsilon}, we introduce a fundamental scalar tau-function $\Delta(\epsilon)$ via the logarithmic derivative transformations
\begin{equation}
F_1(\epsilon) = 6\frac{\partial \ln \Delta(\epsilon)}{\partial(c_1\epsilon)}, \qquad
F_2(\epsilon) = 6\frac{\partial \ln \Delta(\epsilon)}{\partial(c_2\epsilon)}, \qquad \Delta(0) = 1.
\label{eq:F12_log}
\end{equation}
Substituting equation \eqref{eq:F12_log} into the coupled Riccati system \eqref{eq:df12_depsilon} linearizes the equations and causes all higher-order powers of $\epsilon$ beyond quadratic order to vanish identically. Specifically, $\Delta(\epsilon)$ truncates as an exact second-order polynomial in $\epsilon$
\begin{equation}
\Delta(\epsilon) = \left(1 + \frac{c_1\epsilon}{6}f_1\right)\left(1 + \frac{c_2\epsilon}{6}f_2\right) - \frac{c_1 c_2\epsilon^2}{36}(AD - BC),
\label{eq:Delta_2fold}
\end{equation}
where $f_1, f_2, A, B, C$, and $D$ on the right-hand side represent their initial values at $\epsilon = 0$.

Differentiating $\ln\Delta(\epsilon)$ according to equation \eqref{eq:F12_log} immediately yields the explicit rational expressions for the transformed auxiliary potentials $F_1(\epsilon)$ and $F_2(\epsilon)$
\begin{equation}
F_1(\epsilon) = \frac{f_1\left(1 + \frac{c_2\epsilon}{6}f_2\right) - \frac{c_2\epsilon}{6}(AD - BC)}{\Delta(\epsilon)}, \qquad
F_2(\epsilon) = \frac{f_2\left(1 + \frac{c_1\epsilon}{6}f_1\right) - \frac{c_1\epsilon}{6}(AD - BC)}{\Delta(\epsilon)}.
\label{eq:F12_explicit}
\end{equation}

To obtain the simultaneous finite transformations for the four spectral functions $\bm{\Psi}(\epsilon) = \big(\Psi_1(\epsilon), \Phi_1(\epsilon), \Psi_2(\epsilon), \Phi_2(\epsilon)\big)^T$ with initial values $\bm{\Psi}(0) = (\psi_1, \phi_1, \psi_2, \phi_2)^T$, we reformulate the linear ODE system governing the spectral functions as a $4 \times 4$ block-matrix algebraic system $M(\epsilon)\bm{\Psi}(\epsilon) = \bm{\Psi}(0)$, where the coefficient matrix $M(\epsilon)$ is given by
\begin{equation}
M(\epsilon) = \begin{pmatrix}
\left(1 + \dfrac{c_1\epsilon}{6}f_1\right)I_2 & \dfrac{c_2\epsilon}{6}\begin{pmatrix} B & -A \\ D & -C \end{pmatrix} \\[12pt]
\dfrac{c_1\epsilon}{6}\begin{pmatrix} -C & A \\ -D & B \end{pmatrix} & \left(1 + \dfrac{c_2\epsilon}{6}f_2\right)I_2
\end{pmatrix}, \qquad
I_2 = \begin{pmatrix} 1 & 0 \\ 0 & 1 \end{pmatrix}.
\label{eq:M_2fold}
\end{equation}
Inverting the block matrix $M(\epsilon)$ via Cramer's rule, each evolved spectral component is given by the ratio of two $4 \times 4$ determinants, where the denominator is $\det M(\epsilon) = \Delta^2(\epsilon)$ and the numerator determinant formed by replacing the corresponding column of $M(\epsilon)$ with $\bm{\Psi}(0)$ factors out a common divisor $\Delta(\epsilon)$. Canceling the common factor $\Delta(\epsilon)$ yields the exact closed-form two-fold finite transformations for the four spectral functions
\begin{equation}
\begin{aligned}
\Psi_1(\epsilon) &= \frac{\left(1 + \frac{c_2\epsilon}{6}f_2\right)\psi_1 + \frac{c_2\epsilon}{6}(\phi_2 A - \psi_2 B)}{\Delta(\epsilon)}, \\[4pt]
\Phi_1(\epsilon) &= \frac{\left(1 + \frac{c_2\epsilon}{6}f_2\right)\phi_1 + \frac{c_2\epsilon}{6}(\phi_2 C - \psi_2 D)}{\Delta(\epsilon)}, \\[4pt]
\Psi_2(\epsilon) &= \frac{\left(1 + \frac{c_1\epsilon}{6}f_1\right)\psi_2 - \frac{c_1\epsilon}{6}(\phi_1 A - \psi_1 C)}{\Delta(\epsilon)}, \\[4pt]
\Phi_2(\epsilon) &= \frac{\left(1 + \frac{c_1\epsilon}{6}f_1\right)\phi_2 - \frac{c_1\epsilon}{6}(\phi_1 B - \psi_1 D)}{\Delta(\epsilon)}.
\end{aligned}
\label{eq:Psi_2fold}
\end{equation}

Finally, substituting equation \eqref{eq:F12_log} into the evolution equation for the potential $U(\epsilon)$
\begin{equation*}
\frac{dU(\epsilon)}{d\epsilon} = c_1 F_{1,xx}(\epsilon) + c_2 F_{2,xx}(\epsilon) = 6\frac{\partial}{\partial\epsilon}\big(\ln\Delta(\epsilon)\big)_{xx},
\end{equation*}
and integrating with respect to $\epsilon$ over $[0, \epsilon]$ under the initial conditions $U(0) = u$ and $\Delta(0) = 1$, we arrive at the two-fold finite transformation for the SK potential
\begin{equation}
U(\epsilon) = u + 6\frac{\partial^2}{\partial x^2}\ln\Delta(\epsilon),
\label{eq:U_2fold}
\end{equation}
where $\Delta(\epsilon)$ is given explicitly by equation \eqref{eq:Delta_2fold}.

\section{Generalization to $N$-fold Nonlocal Symmetries and Finite Transformations}\label{sec4}

Having established the explicit one-fold and two-fold finite symmetry transformations, we now generalize the localization and integration framework to an arbitrary number of $N$ distinct nonzero spectral parameters $\lambda_1, \lambda_2, \dots, \lambda_N$ ($\lambda_i \neq \pm \lambda_j$ for $i \neq j$) \cite{ybib1,sbib29,xbib11,xbib15,zbib17}. For each $i \in \{1, 2, \dots, N\}$, let $(\psi_i, \phi_i)$ be the corresponding pair of Lax and adjoint Lax eigenfunctions satisfying equations \eqref{eq:2Lax_psi_x}--\eqref{eq:2Lax_phi_t}, and let $f_i$ be the associated auxiliary potential defined by $f_{i,x} = \psi_i\phi_{i,x} - \psi_{i,x}\phi_i$.

By linearly superposing the $N$ nonlocal symmetry characteristics, the infinitesimal variation of the SK potential $u$ takes the form
\begin{equation*}
\sigma_u = \sum_{i=1}^{N} c_i f_{i,xx} = \sum_{i=1}^{N} c_i (\psi_i\phi_{i,xx} - \psi_{i,xx}\phi_i),
\end{equation*}
where $c_1, c_2, \dots, c_N$ are arbitrary constants. To close the prolonged symmetry algebra for all $N$ spectral modes simultaneously, we introduce the pairwise bilinear spectral invariants $A_{ij}, B_{ij}, C_{ij}$, and $D_{ij}$ for every pair of distinct indices $i \neq j$ ($i, j = 1, 2, \dots, N$) by replacing the subscripts $(1, 2)$ with $(i, j)$ in equations \eqref{eq:def_A}--\eqref{eq:def_D}
\begin{align*}
A_{ij} &= \frac{2\psi_{i,xx}\psi_{j,x} - 2\psi_{i,x}\psi_{j,xx} - (\lambda_i - \lambda_j)\psi_i\psi_j}{\lambda_i + \lambda_j},\\ 
B_{ij} &= \frac{2\psi_{i,xx}\phi_{j,x} - 2\psi_{i,x}\phi_{j,xx} - (\lambda_i + \lambda_j)\psi_i\phi_j}{\lambda_i - \lambda_j},\\ 
C_{ij} &= \frac{2\phi_{i,xx}\psi_{j,x} - 2\phi_{i,x}\psi_{j,xx} + (\lambda_i + \lambda_j)\phi_i\psi_j}{\lambda_j - \lambda_i},\\ 
D_{ij} &= \frac{2\phi_{i,xx}\phi_{j,x} - 2\phi_{i,x}\phi_{j,xx} + (\lambda_i - \lambda_j)\phi_i\phi_j}{-\lambda_i - \lambda_j}, 
\end{align*}
which obey the skew-symmetry relations $A_{ji} = -A_{ij}$, $B_{ji} = -C_{ij}$, $C_{ji} = -B_{ij}$, and $D_{ji} = -D_{ij}$. 

Organizing these invariants into the $2 \times 2$ cross-coupling matrix $\Omega_{ij}$ and the $2 \times 2$ interaction matrix $W_{ij}$ for $i \neq j$,
	\begin{equation}\label{eq:Omega_W_ij}
	\Omega_{ij} = \begin{pmatrix} B_{ij} & -A_{ij} \\ D_{ij} & -C_{ij} \end{pmatrix}, \qquad 
	W_{ij} = \begin{pmatrix} D_{ij} & B_{ij} \\ C_{ij} & A_{ij} \end{pmatrix}, \qquad (i \neq j),
	\end{equation}
	one readily checks that $W_{ji} = -W_{ij}^{\top}$, $\Omega_{ij}\Omega_{ji} = \det(W_{ij})I_2$, and $\det(W_{ji}) = \det(W_{ij}) = A_{ij}D_{ij} - B_{ij}C_{ij}$.	
	By virtue of the operator identities \eqref{eq:diag_id1}--\eqref{eq:cross_id4} applied to each pair of indices $(i, j)$, the prolonged infinitesimal variations for the $N$ pairs of spectral functions $\boldsymbol{\psi}_i = (\psi_i, \phi_i)^{\top}$, the auxiliary potentials $f_i$, and the interaction matrices $W_{ij}$ close into an autonomous Lie algebra
	\begin{align}
	\sigma_{\psi_i} &= -\frac{c_i}{6}f_i\psi_i + \sum_{j \neq i}^N\frac{c_j}{6}\left(\phi_j A_{ij} - \psi_j B_{ij}\right), \label{eq:sigma_psii}\\
	\sigma_{\phi_i} &= -\frac{c_i}{6}f_i\phi_i + \sum_{j \neq i}^N\frac{c_j}{6}\left(\phi_j C_{ij} - \psi_j D_{ij}\right), \label{eq:sigma_phii}\\
	\sigma_{f_i} &= -\frac{c_i}{6}f_i^2 - \sum_{j \neq i}^N\frac{c_j}{6}\det(W_{ij}), \label{eq:sigma_fi}\\
	\sigma_{W_{ij}} &= -\left(\frac{c_i}{6}f_i + \frac{c_j}{6}f_j\right)W_{ij} + \sum_{k \neq i,j}^N\frac{c_k}{6}W_{kj}J W_{ik}, \qquad J = \begin{pmatrix} 0 & 1 \\ -1 & 0 \end{pmatrix},  \label{eq:sigma_Wij}
	\end{align}
	where the spectral variations \eqref{eq:sigma_psii}--\eqref{eq:sigma_phii} and the cross-coupling matrix variation can be written compactly in terms of $\Omega_{ij}$ as
	\begin{equation*}
	\sigma_{\boldsymbol{\psi}_i} = -\frac{c_i}{6}f_i\boldsymbol{\psi}_i - \sum_{j \neq i}^N\frac{c_j}{6}\Omega_{ij}\boldsymbol{\psi}_j, \qquad
	\sigma_{\Omega_{ij}} = -\left(\frac{c_i}{6}f_i + \frac{c_j}{6}f_j\right)\Omega_{ij} - \sum_{k \neq i,j}^N\frac{c_k}{6}\Omega_{ik}\Omega_{kj}.
	\end{equation*}
	
	In accordance with Lie's first fundamental theorem, the evolutions of the prolonged variables $F_i(\epsilon)$ and $W_{ij}(\epsilon)$ with respect to the group parameter $\epsilon$ form a completely closed, coupled matrix Riccati system
	\begin{equation}
	\begin{aligned}
	\frac{dF_i(\epsilon)}{d\epsilon} &= -\frac{c_i}{6}F_i^2(\epsilon) - \sum_{j \neq i}^N\frac{c_j}{6}\det\big(W_{ij}(\epsilon)\big), \\
	\frac{dW_{ij}(\epsilon)}{d\epsilon} &= -\left(\frac{c_i}{6}F_i(\epsilon) + \frac{c_j}{6}F_j(\epsilon)\right)W_{ij}(\epsilon) + \sum_{k \neq i,j}^N\frac{c_k}{6}W_{kj}(\epsilon)J W_{ik}(\epsilon),
	\end{aligned}\label{eq:N_Riccati}
	\end{equation}
	for $i, j = 1, 2, \ldots, N$ ($i \neq j$), subject to the initial conditions $F_i(0) = f_i$ and $W_{ij}(0) = W_{ij}$, or equivalently,
	\begin{eqnarray*}
		\frac{d\Omega_{ij}(\epsilon)}{d\epsilon} = -\left(\frac{c_i}{6}F_i(\epsilon) + \frac{c_j}{6}F_j(\epsilon)\right)\Omega_{ij}(\epsilon) - \sum_{k \neq i,j}^N\frac{c_k}{6}\Omega_{ik}(\epsilon)\Omega_{kj}(\epsilon)
	\end{eqnarray*}
	with $\Omega_{ij}(0) = \Omega_{ij}$.

To solve the initial value problem \eqref{eq:N_Riccati} and formulate the $N$-fold finite transformation in a unified algebraic structure, we extend the $4 \times 4$ coefficient matrix \eqref{eq:M_2fold} to a $2N \times 2N$ block matrix $M(\epsilon) = \big(M_{ij}(\epsilon)\big)_{1 \le i,j \le N}$, where each entry $M_{ij}(\epsilon)$ is a $2 \times 2$ submatrix
\begin{equation}
M(\epsilon) = \begin{pmatrix}
\left(1 + \dfrac{c_1\epsilon}{6}f_1\right)I_2 & \dfrac{c_2\epsilon}{6}\Omega_{12} & \cdots & \dfrac{c_N\epsilon}{6}\Omega_{1N} \\[10pt]
\dfrac{c_1\epsilon}{6}\Omega_{21} & \left(1 + \dfrac{c_2\epsilon}{6}f_2\right)I_2 & \cdots & \dfrac{c_N\epsilon}{6}\Omega_{2N} \\[6pt]
\vdots & \vdots & \ddots & \vdots \\[6pt]
\dfrac{c_1\epsilon}{6}\Omega_{N1} & \dfrac{c_2\epsilon}{6}\Omega_{N2} & \cdots & \left(1 + \dfrac{c_N\epsilon}{6}f_N\right)I_2
\end{pmatrix}.
\label{eq:M_Nfold}
\end{equation}

To linearize the high-dimensional nonlinear initial value problem \eqref{eq:N_Riccati}, we introduce the fundamental scalar tau-function $\Delta(\epsilon)$ (with $\Delta(0) = 1$) and express the evolved auxiliary potentials $F_i(\epsilon)$ through the logarithmic derivatives
\begin{equation}
F_i(\epsilon) = 6\frac{\partial \ln \Delta(\epsilon)}{\partial(c_i\epsilon)}, \qquad i = 1, 2, \dots, N.
\label{eq:Fi_log}
\end{equation}

As a consequence of the underlying skew-symmetric structure of the linearized system around $\epsilon = 0$, the determinant of the $2N \times 2N$ block matrix $M(\epsilon)$ in equation~\eqref{eq:M_Nfold} is an exact square of an $N$-th order polynomial in $\epsilon$, namely $\det M(\epsilon) = \Delta^2(\epsilon)$. Specifically, using the pairwise block identity $\Omega_{ij}\Omega_{ji} = \det(W_{ij})I_2$, $\Delta(\epsilon)$ admits the explicit polynomial expansion
\begin{equation}
\begin{aligned}
\Delta(\epsilon) &= \sqrt{\det M(\epsilon)} \\
&= \prod_{i=1}^N \left(1 + \frac{c_i\epsilon}{6}f_i\right) - \sum_{1 \le i < j \le N} \frac{c_i c_j \epsilon^2}{36}\det(W_{ij})\prod_{k \neq i,j}^N \left(1 + \frac{c_k\epsilon}{6}f_k\right) + \cdots + \mathcal{O}(\epsilon^N),
\end{aligned}\label{eq:Delta_Nfold}
\end{equation}
where all quantities on the right-hand side take their initial values at $\epsilon = 0$.

To see why $\det M(\epsilon)$ is a perfect square for any $N \ge 1$, let us write $M(\epsilon) = I_{2N} + K P$ from equation~\eqref{eq:M_Nfold}, where $K = (K_{ij})_{1\le i,j\le N}$ is the $2N \times 2N$ block matrix with $2\times 2$ blocks $K_{ii} = f_i I_2$ and $K_{ij} = \Omega_{ij}$ ($i \neq j$), and $P = \operatorname{diag}\!\left(\frac{c_1\epsilon}{6}I_2, \ldots, \frac{c_N\epsilon}{6}I_2\right)$. Introducing the block-diagonal symplectic matrix $\mathcal{J} = \operatorname{diag}(J, \ldots, J) = I_N \otimes J$ with $J = \begin{pmatrix} 0 & 1 \\ -1 & 0 \end{pmatrix}$ ($\det\mathcal{J} = 1$), it follows directly from the symmetry relations in equation~\eqref{eq:Omega_W_ij} that $(K\mathcal{J})^{\mathsf{T}} = -K\mathcal{J}$, i.e., $K\mathcal{J}$ is a skew-symmetric matrix. Distributing the column weights symmetrically yields the $2N \times 2N$ skew-symmetric matrix
\begin{equation*}
S(\epsilon) = \mathcal{J} + P^{1/2}(K\mathcal{J})P^{1/2}, \qquad S^{\top}(\epsilon) = -S(\epsilon),
\end{equation*}
whose determinant equals that of $M(\epsilon)$ and is therefore the square of its Pfaffian
\begin{equation*}
\det M(\epsilon) = \det S(\epsilon) = \big[\operatorname{Pf}\big(S(\epsilon)\big)\big]^2 = \Delta^2(\epsilon),
\end{equation*}
where $\Delta(\epsilon) = \operatorname{Pf}\big(S(\epsilon)\big)$ uniquely selects the polynomial branch normalized by the initial condition $\Delta(0) = \operatorname{Pf}(\mathcal{J}) = 1$.

Differentiating $\Delta(\epsilon)$ with respect to the group parameters according to equation \eqref{eq:Fi_log}, we immediately obtain the explicit rational expressions for the $N$ transformed auxiliary potentials $F_i(\epsilon)$
\begin{equation}
F_i(\epsilon) = \frac{1}{\Delta(\epsilon)}\frac{\partial \Delta(\epsilon)}{\partial\left(\frac{c_i\epsilon}{6}\right)} = \frac{\Delta_i(\epsilon)}{\Delta(\epsilon)}, \qquad i = 1, 2, \dots, N,
\label{eq:Fi_explicit}
\end{equation}
where $\Delta_i(\epsilon)$ denotes the cofactor polynomial obtained by differentiating $\Delta(\epsilon)$ in equation \eqref{eq:Delta_Nfold} with respect to $\frac{c_i\epsilon}{6}$.

Let us denote the $2N$-component column vector of the $N$ pairs of evolved spectral functions and its initial value at $\epsilon = 0$ explicitly by
\begin{equation*}
\bm{\Psi}(\epsilon) = \big(\Psi_1(\epsilon), \Phi_1(\epsilon), \Psi_2(\epsilon), \Phi_2(\epsilon), \dots, \Psi_N(\epsilon), \Phi_N(\epsilon)\big)^T, \quad
\bm{\Psi}(0) = \big(\psi_1, \phi_1, \psi_2, \phi_2, \dots, \psi_N, \phi_N\big)^T.
\end{equation*}
By solving the $2N$-dimensional linear algebraic system $M(\epsilon)\bm{\Psi}(\epsilon) = \bm{\Psi}(0)$ via Cramer's rule, the evolved spectral functions admit the determinant representations
	\begin{equation}
	\Psi_i(\epsilon) = \frac{\det N_i^{(\psi)}(\epsilon)}{\det M(\epsilon)} = \frac{\Gamma_i^{(\psi)}(\epsilon)}{\Delta(\epsilon)}, \qquad
	\Phi_i(\epsilon) = \frac{\det N_i^{(\phi)}(\epsilon)}{\det M(\epsilon)} = \frac{\Gamma_i^{(\phi)}(\epsilon)}{\Delta(\epsilon)}, \qquad i = 1, 2, \dots, N,
	\label{eq:Psi_Nfold_block}
	\end{equation}
	where $N_i^{(\psi)}(\epsilon)$ and $N_i^{(\phi)}(\epsilon)$ are the $2N \times 2N$ matrices obtained by replacing the $(2i-1)$-th and $2i$-th columns of $M(\epsilon)$ with the initial spectral vector $\bm{\Psi}(0) = (\psi_1, \phi_1, \dots, \psi_N, \phi_N)^T$, respectively, and $\Gamma_i^{(\psi,\phi)}(\epsilon) = \det N_i^{(\psi,\phi)}(\epsilon)/\Delta(\epsilon)$ are $(N-1)$-th order polynomials in $\epsilon$ resulting from the exact factorization of the common divisor $\Delta(\epsilon)$.

	In particular, expanding equation \eqref{eq:Psi_Nfold_block} by block cofactors, the component-wise transformations for the $i$-th pair of spectral functions take the explicit form
	\begin{equation}
	\begin{aligned}
	\Psi_i(\epsilon) &= \frac{1}{\Delta(\epsilon)}\left[\Delta^{(i)}(\epsilon)\psi_i + \sum_{j \neq i}^{N} \frac{c_j\epsilon}{6}\Delta^{(i,j)}(\epsilon)\big(\phi_j A_{ij} - \psi_j B_{ij}\big) + R_i^{(\psi)}(\epsilon)\right], \\
	\Phi_i(\epsilon) &= \frac{1}{\Delta(\epsilon)}\left[\Delta^{(i)}(\epsilon)\phi_i + \sum_{j \neq i}^{N} \frac{c_j\epsilon}{6}\Delta^{(i,j)}(\epsilon)\big(\phi_j C_{ij} - \psi_j D_{ij}\big) + R_i^{(\phi)}(\epsilon)\right],
	\end{aligned}
	\label{eq:Psi_Nfold_comp}
	\end{equation}
	where $\Delta^{(i)}(\epsilon) = \left.\Delta(\epsilon)\right|_{c_i=0}$ and $\Delta^{(i,j)}(\epsilon) = \left.\Delta(\epsilon)\right|_{c_i=c_j=0}$ denote the reduced tau-functions obtained by setting $c_i = 0$ and $c_i = c_j = 0$ in $\Delta(\epsilon)$, respectively, and $R_i^{(\psi,\phi)}(\epsilon)$ represent the higher-order multi-mode cross-coupling terms (proportional to products of two or more off-diagonal blocks $\Omega_{ik}\Omega_{kj}$ with $k \neq i, j$) which only appear for $N \ge 3$. When $N = 2$, one has $\Delta^{(1)}(\epsilon) = 1 + \frac{c_2\epsilon}{6}f_2$, $\Delta^{(1,2)}(\epsilon) = 1$, and $R_i^{(\psi,\phi)}(\epsilon) \equiv 0$, so that equation \eqref{eq:Psi_Nfold_comp} reduces identically to the two-fold finite transformation \eqref{eq:Psi_2fold}.

Under the joint action of the $N$ nonlocal symmetry generators, the evolution of the potential $U(\epsilon)$ (with initial condition $U(0) = u$) with respect to the group parameter $\epsilon$ is governed by the linear superposition of the $N$ auxiliary second derivatives
\begin{equation}
\frac{dU(\epsilon)}{d\epsilon} = \sum_{i=1}^{N} c_i F_{i,xx}(\epsilon).
\label{eq:dU_Nfold}
\end{equation}
By virtue of the chain rule and the logarithmic derivative definition \eqref{eq:Fi_log}, the tau-function $\Delta(\epsilon)$ satisfies the fundamental differential identity
\begin{equation}
\sum_{i=1}^{N} \frac{c_i}{6}F_i(\epsilon) = \sum_{i=1}^{N} c_i \frac{\partial \ln \Delta(\epsilon)}{\partial(c_i\epsilon)} = \frac{\partial}{\partial\epsilon}\ln\Delta(\epsilon).
\label{eq:chain_rule_Delta}
\end{equation}
Substituting equation \eqref{eq:chain_rule_Delta} into equation \eqref{eq:dU_Nfold} and interchanging the order of the spatial differentiation $\partial_x^2$ and the group-parameter differentiation $\partial_\epsilon$, we obtain
\begin{equation}
\frac{dU(\epsilon)}{d\epsilon} = 6\frac{\partial}{\partial\epsilon}\left(\frac{\partial^2}{\partial x^2}\ln\Delta(\epsilon)\right).
\label{eq:dU_log_Delta}
\end{equation}
Integrating equation \eqref{eq:dU_log_Delta} with respect to $\epsilon$ over the interval $[0, \epsilon]$ and using the initial conditions $U(0) = u$ and $\Delta(0) = 1$, we arrive at the closed-form $N$-fold finite transformation for the potential of the SK equation
\begin{equation}
U(\epsilon) = u + 6\frac{\partial^2}{\partial x^2}\ln\Delta(\epsilon).
\label{eq:U_Nfold}
\end{equation}

\medskip
\noindent\textbf{Remark 1.} For $N = 1$ and $N = 2$, equation \eqref{eq:U_Nfold} naturally recovers the one-fold transformation \eqref{eq:1fold_transform} and the two-fold transformation \eqref{eq:U_2fold}, respectively. Regardless of the multiplicity $N$ of the spectral functions involved, the transformed potential $U(\epsilon)$ of the SK equation always preserves the universal second-order logarithmic derivative structure $6\big(\ln\Delta(\epsilon)\big)_{xx}$.

\section{Exact Solutions from Finite Symmetry Transformations}
\label{sec5}

The explicit one-fold, two-fold, and $N$-fold finite symmetry transformations established in Sections~\ref{sec2}--\ref{sec4} provide a systematic and purely algebraic algorithm for generating exact solutions of the SK equation \eqref{eq:SK} from simple seed solutions. In this section, we apply the finite transformations \eqref{eq:1fold_transform}, \eqref{eq:U_2fold}, and \eqref{eq:U_Nfold} to construct diverse families of exact solutions starting from both the trivial zero background and a nontrivial one-soliton seed background.

\subsection{Exact Solutions on the Zero Background $u = 0$}
\label{subsec:zero_seed}

Choosing the trivial seed solution $u(x,t) = 0$, the third-order linear spectral problems \eqref{eq:2Lax_psi_x}--\eqref{eq:2Lax_phi_t} reduce to constant-coefficient partial differential equations
\begin{align}
\psi_{i,xxx} &= \lambda_i\psi_i, & \psi_{i,t} &= -9\lambda_i\psi_{i,xx}, \label{eq:zero_Lax_psi} \\
\phi_{i,xxx} &= -\lambda_i\phi_i, & \phi_{i,t} &= 9\lambda_i\phi_{i,xx}, \label{eq:zero_Lax_phi}
\end{align}
subject to the bilinear spectral constraint
\begin{equation}
\psi_{i,xx}\phi_{i,x} - \psi_{i,x}\phi_{i,xx} - \lambda_i\psi_i\phi_i = 0,
\label{eq:zero_constraint}
\end{equation}
while the compatible Pfaffian system \eqref{eq:f_xt} for the auxiliary potential $f_i(x,t)$ simplifies to
\begin{equation}
f_{i,x} = \psi_i\phi_{i,x} - \psi_{i,x}\phi_i, \qquad
f_{i,t} = 9\lambda_i\left(3\psi_i\phi_{i,xx} - 4\psi_{i,x}\phi_{i,x} + 3\psi_{i,xx}\phi_i\right).
\label{eq:zero_f_xt}
\end{equation}
Depending on the choice of spectral parameters $\lambda_i$ and the fundamental modes of equations \eqref{eq:zero_Lax_psi}--\eqref{eq:zero_Lax_phi}, we obtain several distinct classes of exact solutions.

\subsubsection{One-soliton and periodic wave solutions ($N = 1$)}

For a single nonzero spectral parameter $\lambda_1 = \lambda \neq 0$, the characteristic equations $r^3 = \lambda$ and $s^3 = -\lambda$ associated with equations \eqref{eq:zero_Lax_psi}--\eqref{eq:zero_Lax_phi} admit three roots each. Substituting a single pair of exponential modes $\psi = e^{r x - 9\lambda r^2 t + \theta_1}$ and $\phi = e^{s x + 9\lambda s^2 t + \theta_2}$ into the bilinear constraint \eqref{eq:zero_constraint} gives the algebraic selection rule
\begin{equation}
r s (r - s) - \lambda = 0 \quad \Longleftrightarrow \quad s^2 - r s + r^2 = 0 \quad \Longleftrightarrow \quad s = -\omega r \;\text{ or }\; s = -\omega^2 r,
\label{eq:selection_rule}
\end{equation}
where $\omega = e^{2\pi i/3} = -\frac{1}{2} + i\frac{\sqrt{3}}{2}$ is the primitive cube root of unity (note that the trivial pairing $s = -r$ violates equation \eqref{eq:selection_rule} for $\lambda \neq 0$). Under the selection rule \eqref{eq:selection_rule}, the root sum $r + s$ satisfies $(r + s)^3 = -3\sqrt{3}i\lambda$ (for $s = -\omega r$) or $(r + s)^3 = 3\sqrt{3}i\lambda$ (for $s = -\omega^2 r$), and the temporal frequency automatically obeys $-9\lambda(r^2 - s^2) = (r + s)^5$, so that the product $\psi\phi$ always forms a traveling-wave exponential $\exp\big[(r + s)x + (r + s)^5 t + \xi_0\big]$.

\medskip
\noindent\textbf{(i) Standard bell-shaped one-soliton solution for $\lambda = \frac{i}{3\sqrt{3}}k^3$.}
To obtain a real soliton exponent $r + s = k \in \mathbb{R}\setminus\{0\}$ from equation \eqref{eq:selection_rule}, we take the purely imaginary spectral parameter $\lambda = \frac{i}{3\sqrt{3}}k^3$ and choose the complex-conjugate root pair
\begin{equation*}
r = \frac{k}{\sqrt{3}}e^{i\pi/6} = \frac{k}{2} + i\frac{k}{2\sqrt{3}}, \qquad
s = -\omega r = \frac{k}{\sqrt{3}}e^{-i\pi/6} = \frac{k}{2} - i\frac{k}{2\sqrt{3}} = r^*.
\label{eq:rs_soliton}
\end{equation*}
Under this parametrization, $-9\lambda r^2 = \frac{1}{2}k^5 - i\frac{\sqrt{3}}{6}k^5$ and $9\lambda s^2 = \frac{1}{2}k^5 + i\frac{\sqrt{3}}{6}k^5$, so that the spectral and adjoint spectral functions form a complex-conjugate pair
\begin{equation}
\psi(x,t) = \exp\left[\frac{k}{2}(x + k^4 t) + i\frac{k}{2\sqrt{3}}(x - k^4 t) + \frac{\xi_0}{2}\right], \qquad
\phi(x,t) = \psi^*(x,t),
\label{eq:1sol_psi_phi}
\end{equation}
where $\xi_0 \in \mathbb{R}$ is an arbitrary phase constant. Direct substitution confirms that equation \eqref{eq:1sol_psi_phi} satisfies the Lax pair \eqref{eq:zero_Lax_psi}--\eqref{eq:zero_Lax_phi} and the bilinear constraint \eqref{eq:zero_constraint} identically. Substituting equation \eqref{eq:1sol_psi_phi} into the Pfaffian system \eqref{eq:zero_f_xt} yields
\begin{equation*}
f_x = -\frac{i}{\sqrt{3}}k\, e^{\xi}, \qquad
f_t = -\frac{i}{\sqrt{3}}k^5 e^{\xi}, \qquad
\xi = k(x + k^4 t) + \xi_0,
\end{equation*}
which integrates immediately to the auxiliary potential
\begin{equation*}
f(x,t) = f_0 - \frac{i}{\sqrt{3}}e^{\xi}, \qquad \xi = k(x + k^4 t) + \xi_0.
\label{eq:1sol_f}
\end{equation*}
Choosing the symmetry constant $c = i\tilde{c}$ ($\tilde{c} \in \mathbb{R}\setminus\{0\}$) and setting $f_0 = 0$ so that $\frac{c\epsilon}{6}f = \frac{\tilde{c}\epsilon}{6\sqrt{3}}e^{\xi}$ is real-valued, the one-fold tau-function \eqref{eq:Delta_1fold} becomes
\begin{equation}
\Delta(\epsilon) = 1 + \frac{\tilde{c}\epsilon}{6\sqrt{3}}e^{\xi}.
\label{eq:Delta_1sol}
\end{equation}
For $\tilde{c}\epsilon > 0$, substituting equation \eqref{eq:Delta_1sol} into the one-fold finite transformation \eqref{eq:1fold_transform} produces the globally regular, bell-shaped one-soliton solution of the SK equation \eqref{eq:SK}
\begin{equation}
U(\epsilon) = 6\frac{\partial^2}{\partial x^2}\ln\left(1 + \frac{\tilde{c}\epsilon}{6\sqrt{3}}e^{\xi}\right)
= \frac{3}{2}k^2 \operatorname{sech}^2\left(\frac{k(x + k^4 t) + \tilde{\xi}_0}{2}\right),
\label{eq:U_1soliton}
\end{equation}
where $\tilde{\xi}_0 = \xi_0 + \ln\left(\frac{\tilde{c}\epsilon}{6\sqrt{3}}\right)$ is the soliton center. Meanwhile, the transformed Lax eigenfunctions on the one-soliton background are given explicitly by $\Psi(\epsilon) = \psi/\Delta(\epsilon)$ and $\Phi(\epsilon) = \psi^*/\Delta(\epsilon)$.

\medskip
\noindent\textbf{(ii) Trigonometric periodic wave solution for a real spectral parameter $\lambda = \frac{1}{3\sqrt{3}}k^3$.}
On the other hand, if the spectral parameter $\lambda$ is real and nonzero, let us set $\lambda = \frac{1}{3\sqrt{3}}k^3$ ($k \in \mathbb{R}\setminus\{0\}$), which corresponds to a purely imaginary composite exponent $r + s = i k$ with real wave number $k$. Then the characteristic roots satisfying the selection rule \eqref{eq:selection_rule} are given by
\begin{equation*}
r = \frac{k}{\sqrt{3}}e^{i 2\pi/3} = -\frac{k}{2\sqrt{3}} + i\frac{k}{2}, \qquad
s = -\omega r = \frac{k}{\sqrt{3}}e^{i\pi/3} = \frac{k}{2\sqrt{3}} + i\frac{k}{2},
\label{eq:rs_periodic}
\end{equation*}
with $r + s = i k$ and $r - s = -\frac{k}{\sqrt{3}}$. The corresponding spectral functions solving equations \eqref{eq:zero_Lax_psi}--\eqref{eq:zero_constraint} take the form
\begin{equation}
\begin{aligned}
\psi(x,t) &= \exp\left[-\frac{k}{2\sqrt{3}}(x - k^4 t) + i\frac{k}{2}(x + k^4 t) + i\frac{\theta_0}{2}\right], \\
\phi(x,t) &= \exp\left[\frac{k}{2\sqrt{3}}(x - k^4 t) + i\frac{k}{2}(x + k^4 t) + i\frac{\theta_0}{2}\right],
\end{aligned}
\label{eq:per_psi_phi}
\end{equation}
where $\theta_0 \in \mathbb{R}$ is an arbitrary real constant. Notice that the real exponential factors in $\psi$ and $\phi$ have opposite signs and cancel out in the product $\psi\phi = e^{i\Theta}$, where $\Theta = k(x + k^4 t) + \theta_0$. Substituting equation \eqref{eq:per_psi_phi} into the Pfaffian system \eqref{eq:zero_f_xt} yields
\begin{equation*}
f_x = \frac{k}{\sqrt{3}}e^{i\Theta}, \qquad
f_t = \frac{k^5}{\sqrt{3}}e^{i\Theta} \quad \Longrightarrow \quad
f(x,t) = f_0 - \frac{i}{\sqrt{3}}e^{i\Theta}.
\label{eq:per_f}
\end{equation*}
Setting $f_0 = 0$ and choosing $c = i\tilde{c}$ with $\frac{\tilde{c}\epsilon}{6\sqrt{3}} = 1$ (or absorbing a unimodular factor into $\theta_0$), so that $\Delta(\epsilon) = 1 + e^{i\Theta}$, the one-fold finite transformation \eqref{eq:1fold_transform} yields the exact real-valued trigonometric periodic traveling wave solution of the SK equation \eqref{eq:SK}
\begin{equation*}
U(\epsilon) = 6\frac{\partial^2}{\partial x^2}\ln\big(1 + e^{i[k(x + k^4 t) + \theta_0]}\big)
= -\frac{3}{2}k^2 \sec^2\left(\frac{k(x + k^4 t) + \theta_0}{2}\right).
\label{eq:U_periodic}
\end{equation*}

\subsubsection{Two-soliton and breather solutions ($N = 2$)}

\noindent\textbf{(i) Two-soliton solution and elastic interaction.}
To construct the real-valued two-soliton solution via the two-fold finite transformation \eqref{eq:U_2fold}, we take two distinct imaginary spectral parameters $\lambda_1 = \frac{i}{3\sqrt{3}}k_1^3$ and $\lambda_2 = \frac{i}{3\sqrt{3}}k_2^3$ associated with two real soliton wave numbers $k_1, k_2 \in \mathbb{R}\setminus\{0\}$ ($k_1 \neq \pm k_2$, ensuring $\lambda_1 \neq \pm\lambda_2$). 
Following equation~\eqref{eq:1sol_psi_phi}, for real wave numbers $k_j \in \mathbb{R}\setminus\{0\}$ and real phase constants $\xi_{j0} \in \mathbb{R}$, the two pairs of complex-conjugate spectral functions are given by
\begin{equation}
\psi_j(x,t) = \exp\left[\frac{k_j}{2}(x + k_j^4 t) + i\frac{k_j}{2\sqrt{3}}(x - k_j^4 t) + \frac{\xi_{j0}}{2}\right], \qquad
\phi_j(x,t) = \psi_j^*(x,t), \qquad j = 1, 2,
\label{eq:2sol_psi_phi}
\end{equation}
with the corresponding auxiliary potentials $f_j(x,t) = -\frac{i}{\sqrt{3}}e^{\xi_j}$, where $\xi_j = k_j(x + k_j^4 t) + \xi_{j0}$ ($j = 1, 2$). Substituting equation \eqref{eq:2sol_psi_phi} into the bilinear coupling invariants $A, B, C$, and $D$ defined in equations \eqref{eq:def_A}--\eqref{eq:def_D}, direct algebraic evaluation gives
\begin{equation*}
AD - BC = -\frac{1}{3}\left[1 - \frac{(k_1 - k_2)^2\left(k_1^2 - k_1 k_2 + k_2^2\right)}{(k_1 + k_2)^2\left(k_1^2 + k_1 k_2 + k_2^2\right)}\right]e^{\xi_1 + \xi_2}.
\label{eq:AD_BC_2sol}
\end{equation*}
Setting $c_j = i\tilde{c}_j$ ($\tilde{c}_j \epsilon > 0$) and absorbing the positive constants $\frac{\tilde{c}_j\epsilon}{6\sqrt{3}}$ into the phase shifts $\xi_{j0}$ ($j = 1, 2$), the two-fold polynomial tau-function \eqref{eq:Delta_2fold} simplifies directly to the Hirota bilinear form
\begin{equation}
\Delta(\epsilon) = 1 + e^{\xi_1} + e^{\xi_2} + a_{12}e^{\xi_1 + \xi_2},
\label{eq:Delta_2soliton}
\end{equation}
where the phase-shift interaction coefficient $a_{12}$ is given by
\begin{equation}
a_{12} = \frac{(k_1 - k_2)^2\left(k_1^2 - k_1 k_2 + k_2^2\right)}{(k_1 + k_2)^2\left(k_1^2 + k_1 k_2 + k_2^2\right)}.
\label{eq:a12_SK}
\end{equation}
Notice that the characteristic factor $\frac{k_1^2 - k_1 k_2 + k_2^2}{k_1^2 + k_1 k_2 + k_2^2}$ in equation \eqref{eq:a12_SK} originates directly from the denominators $\lambda_1 \mp \lambda_2 = \frac{i}{3\sqrt{3}}(k_1^3 \mp k_2^3)$ in the bilinear spectral invariants $A, B, C, D$ in equations \eqref{eq:def_A}--\eqref{eq:def_D}, which is the hallmark of the  SK equation in contrast to the fifth-order Lax-KdV equation where $a_{12} = \frac{(k_1 - k_2)^2}{(k_1 + k_2)^2}$. Substituting equation \eqref{eq:Delta_2soliton} into equation \eqref{eq:U_2fold} yields the exact two-soliton solution
\begin{eqnarray}\label{eq:U_2soliton}
U(\epsilon) &=& 6\frac{\partial^2}{\partial x^2}\ln\left(1 + e^{\xi_1} + e^{\xi_2} + a_{12}e^{\xi_1 + \xi_2}\right)\\
&=& 6\frac{k_1^2 e^{\xi_1} + k_2^2 e^{\xi_2} + \left[(k_1 - k_2)^2 + a_{12}(k_1 + k_2)^2\right]e^{\xi_1 + \xi_2} + a_{12}\left(k_1^2 e^{\xi_2} + k_2^2 e^{\xi_1}\right)e^{\xi_1 + \xi_2}}{\left(1 + e^{\xi_1} + e^{\xi_2} + a_{12}e^{\xi_1 + \xi_2}\right)^2}.
\nonumber
\end{eqnarray}
Since $a_{12} > 0$ for any $k_1 \neq \pm k_2$ ($k_1, k_2 \in \mathbb{R}\setminus\{0\}$), $\Delta(\epsilon)$ is strictly positive for all $(x,t) \in \mathbb{R}^2$, ensuring that the two-soliton solution \eqref{eq:U_2soliton} is globally regular and describes the elastic collision of two bell-shaped solitons with amplitudes $\frac{3}{2}k_1^2$ and $\frac{3}{2}k_2^2$, experiencing a phase shift $\delta_{12} = \ln a_{12}$ after interaction.

More generally, for an arbitrary integer $N \ge 3$ with $\lambda_j = \frac{i}{3\sqrt{3}}k_j^3$ ($k_j \in \mathbb{R}\setminus\{0\}$, $k_j \neq \pm k_l$ for $j \neq l$), the $N$-fold finite transformation \eqref{eq:U_Nfold} generates the globally regular $N$-soliton solution on the zero background, where the $N$-th order polynomial tau-function \eqref{eq:Delta_Nfold} reduces to
\begin{equation*}
\Delta(\epsilon) = \sum_{\mu = 0, 1} \exp\left(\sum_{j=1}^{N} \mu_j \xi_j + \sum_{1 \le j < l \le N} \mu_j \mu_l \ln a_{jl}\right), \quad
a_{jl} = \frac{(k_j - k_l)^2\left(k_j^2 - k_j k_l + k_l^2\right)}{(k_j + k_l)^2\left(k_j^2 + k_j k_l + k_l^2\right)},
\label{eq:Delta_Nsoliton}
\end{equation*}
where the outer sum runs over all binary multi-indices $\mu = (\mu_1, \mu_2, \dots, \mu_N) \in \{0, 1\}^N$. Since $a_{jl} > 0$ for all distinct real wave numbers, the $N$-soliton solution $U(\epsilon) = 6\big(\ln\Delta(\epsilon)\big)_{xx}$ is completely free of singularities and undergoes purely pairwise elastic collisions as $t \to \pm\infty$.

\medskip
\noindent\textbf{(ii) Second-order oscillatory breather solution.}

Furthermore, if we choose the two wave numbers $k_1$ and $k_2$ in the two-fold transformation \eqref{eq:Delta_2soliton} to be a complex-conjugate pair with symmetric phase constants
\begin{equation*}
k_1 = \alpha + i\beta, \qquad k_2 = k_1^* = \alpha - i\beta, \qquad \xi_{20} = \xi_{10}^* = \eta_{\text{R}0} - i\eta_{\text{I}0}, \qquad (\alpha, \beta \in \mathbb{R}\setminus\{0\}),
\label{eq:breather_k12}
\end{equation*}
corresponding to $\lambda_2 = -\lambda_1^*$ (where the two exponential branches $\psi_j$ and $\phi_j$ in equation~\eqref{eq:2sol_psi_phi} are analytically continued independently via their explicit exponential forms rather than $\phi_j = \psi_j^*$, so that they obey the cross-conjugate pairing relations $\phi_1 = \psi_2^*$ and $\phi_2 = \psi_1^*$), the complex phases decompose as $\xi_1 = \eta_R + i\eta_I$ and $\xi_2 = \xi_1^* = \eta_R - i\eta_I$, where the real envelope phase $\eta_R$ and the internal carrier phase $\eta_I$ are given explicitly by
\begin{equation}
\begin{aligned}
\eta_{\text{R}}(x,t) &= \alpha\left[x + \left(\alpha^4 - 10\alpha^2\beta^2 + 5\beta^4\right)t\right] + \eta_{\text{R}0}, \\
\eta_{\text{I}}(x,t) &= \beta\left[x + \left(5\alpha^4 - 10\alpha^2\beta^2 + \beta^4\right)t\right] + \eta_{\text{I}0}.
\end{aligned}
\label{eq:breather_phases}
\end{equation}
Under this complex-conjugate pairing, the interaction coefficient \eqref{eq:a12_SK} becomes a strictly real constant
\begin{equation}
a_{12} = \frac{\beta^2\left(3\beta^2 - \alpha^2\right)}{\alpha^2\left(3\alpha^2 - \beta^2\right)}.
\label{eq:breather_a12}
\end{equation}
Consequently, the two-fold tau-function \eqref{eq:Delta_2soliton} reduces to the real-valued elementary form
\begin{equation*}
\Delta(\epsilon) = 1 + 2e^{\eta_{\text{R}}}\cos\eta_{\text{I}} + a_{12}e^{2\eta_{\text{R}}}.
\label{eq:Delta_breather}
\end{equation*}
To guarantee that $\Delta(\epsilon) > 0$ holds strictly on the entire $(x,t)$-plane for arbitrary initial phases $(\eta_{R0}, \eta_{I0})$ yielding a genuinely non-stationary breathing wave with distinct envelope and carrier velocities, the quadratic discriminant with respect to $e^{\eta_R}$ must be negative, i.e., $a_{12} > 1$. Noting that $a_{12} - 1 = \frac{3(\beta^4 - \alpha^4)}{\alpha^2(3\alpha^2 - \beta^2)}$, this condition holds if and only if
\begin{equation}\label{eq:breather_reg_cond}
1 < \frac{|\beta|}{|\alpha|} < \sqrt{3}.
\end{equation}
Note that at the degenerate boundary $|\beta| = |\alpha|$, one has $a_{12} = 1$ and the envelope and carrier phases propagate at the identical velocity $4\alpha^4$, in this limiting case, $\Delta(\epsilon) = (e^{\eta_R} + \cos\eta_I)^2 + \sin^2\eta_I$ vanishes only when $\eta_R = 0$ and $\eta_I \equiv \pi \pmod{2\pi}$, so choosing initial phases with $\eta_{I0} - (\beta/\alpha)\eta_{R0} \not\equiv \pi \pmod{2\pi}$ avoids the zeros and yields a smooth traveling wave of permanent profile rather than a breathing wave.

Within the nonsingular breather regime~\eqref{eq:breather_reg_cond}, we introduce the real shift $\theta_0 = \frac{1}{2}\ln a_{12}$ so that $\Delta(\epsilon) = 2\sqrt{a_{12}}\,e^{\eta_R}\!\left[\cosh(\eta_R + \theta_0) + \frac{1}{\sqrt{a_{12}}}\cos\eta_I\right]$. Substituting this expression into $U(\epsilon) = 6\big(\ln\Delta(\epsilon)\big)_{xx}$ yields the symmetric hyperbolic-trigonometric closed-form breather solution of the SK equation~\eqref{eq:SK}
\begin{equation*}
U(\epsilon) = 6\,\frac{\left(\alpha^2 - \frac{\beta^2}{a_{12}}\right) + \frac{1}{\sqrt{a_{12}}}\Big[(\alpha^2 - \beta^2)\cosh(\eta_R + \theta_0)\cos\eta_I + 2\alpha\beta\sinh(\eta_R + \theta_0)\sin\eta_I\Big]}{\left[\cosh(\eta_R + \theta_0) + \frac{1}{\sqrt{a_{12}}}\cos\eta_I\right]^2}.
\end{equation*}
Physically, the hyperbolic functions $\cosh(\eta_R + \theta_0)$ and $\sinh(\eta_R + \theta_0)$ govern the localized wave packet propagating with envelope velocity $v_{\mathrm{env}} = -(\alpha^4 - 10\alpha^2\beta^2 + 5\beta^4)$, while the trigonometric factors $\cos\eta_I$ and $\sin\eta_I$ describe the internal periodic breathing oscillation traveling at phase velocity $v_{\mathrm{car}} = -(5\alpha^4 - 10\alpha^2\beta^2 + \beta^4)$.

\subsection{Composite Wave Interaction Solutions on a Nontrivial Soliton Background}
\label{subsec:soliton_seed}

In Section~\ref{subsec:zero_seed}, the multi-soliton and breather solutions were constructed from the trivial zero seed $u = 0$. Remarkably, because the $N$-fold finite transformation \eqref{eq:U_Nfold} holds covariantly for any seed solution $\tilde{u}(x,t)$ of the SK equation \eqref{eq:SK} and because equation \eqref{eq:Psi_2fold} (or equation \eqref{eq:Psi_Nfold_block}) provides the closed-form dressed eigenfunctions simultaneously, we can take a nontrivial localized wave as the initial seed potential to construct exact composite wave interaction solutions.

Specifically, let us choose the standard bell-shaped single-soliton solution \eqref{eq:U_1soliton} generated at the spectral parameter $\lambda_0 = \frac{i}{3\sqrt{3}}k_0^3$ ($k_0 \in \mathbb{R}\setminus\{0\}$) as the nontrivial seed background
\begin{equation}
\tilde{u}(x,t) = 6\frac{\partial^2}{\partial x^2}\ln\tau_0(x,t) = \frac{3}{2}k_0^2\operatorname{sech}^2\left(\frac{\xi_0}{2}\right), \qquad
\tau_0(x,t) = 1 + e^{\xi_0}, \qquad \xi_0 = k_0(x + k_0^4 t) + \xi_{00}.
\label{eq:seed_1sol}
\end{equation}
By virtue of the dressed eigenfunction transformation \eqref{eq:Psi_2fold} and the dressed auxiliary potential
formula \eqref{eq:F12_explicit} viewing $\tilde{u}(x, t)$ as the result of a preliminary one-fold transformation with parameter $\lambda_0$, for any new spectral parameter $\lambda_j = \frac{i}{3\sqrt{3}}k_j^3$ ($k_j^3 \neq \pm k_0^3$, i.e., $\lambda_j \neq \pm \lambda_0$), the Lax eigenfunctions $(\tilde{\psi}_j, \tilde{\phi}_j)$ and the corresponding dressed bilinear potentials on the single-soliton background $\tilde{u}(x, t)$ are obtained purely algebraically as
\begin{equation}\label{eq:dressed_fj}
\begin{aligned}
&\tilde{\psi}_j(x, t) = \frac{1 + \gamma_{0j} e^{\xi_0}}{1 + e^{\xi_0}}\psi_j^{(0)}, \qquad 
\tilde{\phi}_j(x, t) = \frac{1 + \hat{\gamma}_{0j} e^{\xi_0}}{1 + e^{\xi_0}}\phi_j^{(0)}, \\
&\tilde{f}_j(x, t) = -\frac{i}{\sqrt{3}}\frac{1 + a_{0j}e^{\xi_0}}{1 + e^{\xi_0}}e^{\xi_j}, \qquad 
\tilde{f}_1\tilde{f}_2 - \left(\tilde{A}_{12}\tilde{D}_{12} - \tilde{B}_{12}\tilde{C}_{12}\right) = -\frac{1}{3}a_{12}\frac{1 + a_{01}a_{02}e^{\xi_0}}{1 + e^{\xi_0}}e^{\xi_1+\xi_2},
\end{aligned}
\end{equation}
where $\psi_j^{(0)}$ and $\phi_j^{(0)}$ denote the zero-background exponential modes in equation~\eqref{eq:2sol_psi_phi}, analytically continued via their explicit exponential forms for complex $k_j$, with $\xi_j = k_j(x + k_j^4 t) + \xi_{j0}$, and the spectral phase-shift factors
$\gamma_{0j}, \hat{\gamma}_{0j}$ and the coupling coefficient $a_{0j} = \gamma_{0j}\hat{\gamma}_{0j}$ are given by
\begin{small}
\begin{equation*}
\gamma_{0j} = \frac{(k_j - k_0)\left(k_j^2 - k_0^2 + i\sqrt{3}k_0 k_j\right)}{(k_j + k_0)\left(k_j^2 + k_0 k_j + k_0^2\right)}, 
\hat{\gamma}_{0j} = \frac{(k_j - k_0)\left(k_j^2 - k_0^2 - i\sqrt{3}k_0 k_j\right)}{(k_j + k_0)\left(k_j^2 + k_0 k_j + k_0^2\right)}, 
a_{0j} = \frac{(k_j - k_0)^2\left(k_j^2 - k_0 k_j + k_0^2\right)}{(k_j + k_0)^2\left(k_j^2 + k_0 k_j + k_0^2\right)}.
\end{equation*}
\end{small}
Applying a subsequent $N$-fold finite transformation \eqref{eq:U_Nfold} to the seed potential $\tilde{u}(x,t)$ yields the composite potential
\begin{equation}
U(\epsilon) = \tilde{u}(x,t) + 6\frac{\partial^2}{\partial x^2}\ln\widetilde{\Delta}(\epsilon) = 6\frac{\partial^2}{\partial x^2}\ln\tau_{\text{int}}(x,t;\epsilon), \qquad
\widetilde{\Delta}(\epsilon) = \frac{\tau_{\text{int}}(x,t;\epsilon)}{\tau_0(x,t)},
\label{eq:U_composite_general}
\end{equation}
where $\widetilde{\Delta}(\epsilon)$ is the dressed polynomial tau-function constructed from the dressed initial data $\tilde{f}_j, \tilde{A}_{jl}, \tilde{B}_{jl}, \tilde{C}_{jl}, \tilde{D}_{jl}$ on the background $\tilde{u}(x,t)$. In what follows, we perform a two-fold transformation ($N = 2$) on the single-soliton seed \eqref{eq:seed_1sol} to investigate two distinct types of composite nonlinear wave interactions.

\subsubsection{Interaction between a soliton and a periodically modulated breather}

To construct the exact interaction solution between a bell-shaped soliton and a periodically modulated breather, we apply the two-fold finite transformation ($N = 2$) to the single-soliton seed \eqref{eq:seed_1sol} and choose a complex-conjugate pair of wave numbers $k_1 = \alpha + i\beta$ and $k_2 = k_1^* = \alpha - i\beta$ ($\alpha, \beta \in \mathbb{R}\setminus\{0\}$), with the envelope phase $\eta_{\text{R}}(x,t)$ and carrier phase $\eta_{\text{I}}(x,t)$ given in equation \eqref{eq:breather_phases}.

In addition to the breather self-interaction coefficient $a_{12} = \frac{\beta^2(3\beta^2 - \alpha^2)}{\alpha^2(3\alpha^2 - \beta^2)}$ defined in equation \eqref{eq:breather_a12}, the cross-coupling between the seed soliton $k_0$ and the complex-conjugate modes $k_1, k_2$ is governed by the complex-conjugate coupling constants $a_{02} = a_{01}^*$, where
\begin{equation*}
a_{01} = \frac{(k_1 - k_0)^2\left(k_1^2 - k_0 k_1 + k_0^2\right)}{(k_1 + k_0)^2\left(k_1^2 + k_0 k_1 + k_0^2\right)} = a_{\text{R}} + i a_{\text{I}}, \qquad
|a_{01}|^2 = a_{\text{R}}^2 + a_{\text{I}}^2,
\label{eq:a01_complex}
\end{equation*}
with $a_{\text{R}} = \operatorname{Re}(a_{01})$ and $a_{\text{I}} = \operatorname{Im}(a_{01})$ being real constants determined solely by $(k_0, \alpha, \beta)$. Substituting the dressed quantities \eqref{eq:dressed_fj} into the two-fold tau-function \eqref{eq:Delta_2fold} and choosing symmetric group parameters $c_j = i\tilde{c}_j$ with $\frac{\tilde{c}_1\epsilon}{6\sqrt{3}} = \frac{\tilde{c}_2\epsilon}{6\sqrt{3}} = \frac{\kappa}{2} > 0$, we obtain the strictly real-valued dressed tau-function $\widetilde{\Delta}_{\text{SB}}(\epsilon) = \tau_{\text{SB}}(x,t)/(1 + e^{\xi_0})$, where the composite tau-function $\tau_{\text{SB}}(x,t)$ takes the explicit form
\begin{equation}
\begin{aligned}
\tau_{\text{SB}}(x,t) &= \left(1 + \kappa e^{\eta_{\text{R}}}\cos\eta_{\text{I}} + \frac{\kappa^2}{4}a_{12}e^{2\eta_{\text{R}}}\right) \\
&\quad + e^{\xi_0}\left[1 + \kappa\left(a_{\text{R}}\cos\eta_{\text{I}} - a_{\text{I}}\sin\eta_{\text{I}}\right)e^{\eta_{\text{R}}} + \frac{\kappa^2}{4}|a_{01}|^2 a_{12}e^{2\eta_{\text{R}}}\right].
\end{aligned}
\label{eq:tau_SB}
\end{equation}
Under the regularity condition $1 < \frac{|\beta|}{|\alpha|} < \sqrt{3}$ in equation \eqref{eq:breather_reg_cond} (so that $a_{12} > 1$), the discriminants of both quadratic forms in $e^{\eta_{\text{R}}}$ inside the parentheses and brackets of equation \eqref{eq:tau_SB} are strictly negative: $\kappa^2(\cos^2\eta_{\text{I}} - a_{12}) \le \kappa^2(1 - a_{12}) < 0$ and $\kappa^2|a_{01}|^2(\cos^2(\eta_{\text{I}} + \varphi_{01}) - a_{12}) \le \kappa^2|a_{01}|^2(1 - a_{12}) < 0$, where $\varphi_{01} = \arg(a_{01})$. Consequently, $\tau_{\text{SB}}(x,t) > 0$ holds everywhere on the $(x,t)$-plane, and substituting equation \eqref{eq:tau_SB} into equation \eqref{eq:U_composite_general} yields a globally smooth soliton-breather interaction solution
\begin{equation}
U_{\text{SB}}(x,t) = \frac{3}{2}k_0^2\operatorname{sech}^2\left(\frac{\xi_0}{2}\right) + 6\frac{\partial^2}{\partial x^2}\ln\widetilde{\Delta}_{\text{SB}}(\epsilon) = 6\frac{\partial^2}{\partial x^2}\ln\tau_{\text{SB}}(x,t).
\label{eq:U_SB}
\end{equation}
Asymptotic analysis as $t \to \pm\infty$ shows that when the bell-shaped seed soliton propagating with velocity $v_0 = -k_0^4$ collides with the periodically modulated breather packet propagating with envelope velocity $v_{\mathrm{env}} = -(\alpha^4 - 10\alpha^2\beta^2 + 5\beta^4)$, the interaction is completely elastic. Specifically, for $k_0 > 0$, $\alpha > 0$, and $v_0 < v_{\mathrm{env}}$, defining each phase shift as the post-collision phase constant ($t \to +\infty$) minus the pre-collision phase constant ($t \to -\infty$), the seed soliton experiences a total phase shift $\Delta\xi_0 = -2\ln|a_{01}|$ shifting from $\xi_0 + 2\ln|a_{01}|$ before collision to $\xi_0$ after collision, whereas the breather undergoes an envelope phase shift $\Delta\eta_R = \ln|a_{01}|$ accompanied by an internal carrier phase shift $\Delta\eta_I = \varphi_{01} = \arg(a_{01}) = \operatorname{atan2}(a_I, a_R)$ with the signs reversed if $\alpha(v_{\mathrm{env}} - v_0) < 0$.

\begin{figure}[htbp]
	\centering
	\begin{subfigure}[b]{0.35\textwidth}
		\centering
		\includegraphics[width=\textwidth]{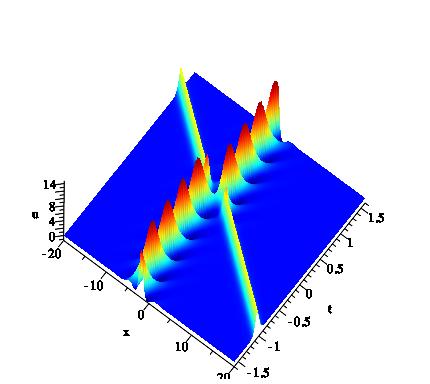}
		\caption{3D surface}
		\label{fig:sb_3d}
	\end{subfigure}
	\hfill\hspace{-5em}
	\begin{subfigure}[b]{0.23\textwidth}
		\centering
		\includegraphics[width=\textwidth]{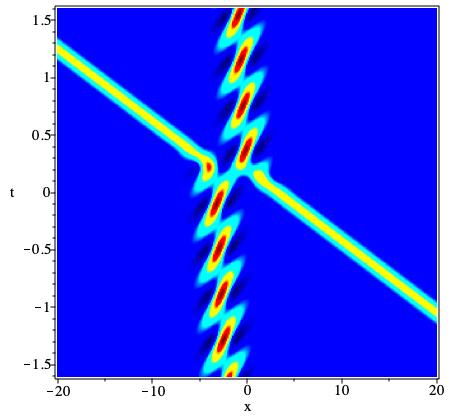}
		\caption{Density plot}
		\label{fig:sb_density}
	\end{subfigure}
	\hfill\hspace{-3em}
	\begin{subfigure}[b]{0.28\textwidth}
		\centering
		\includegraphics[width=\textwidth]{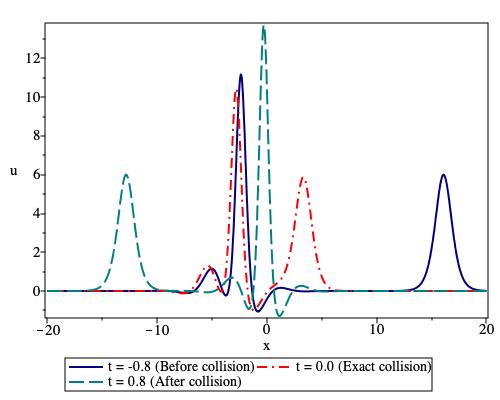}
		\caption{Wave profiles}
		\label{fig:sb_slices}
	\end{subfigure}
	\caption{Elastic interaction between the bell-shaped seed soliton and the oscillatory breather solution $U_{\text{SB}}(x,t)$ given by equation \eqref{eq:U_SB} with parameters $\alpha = 1$, $\beta = 7/5$, $k_0 = 2$, $\kappa = 2$, $\xi_{00} = 0$, $\eta_{\text{R}0} = -\ln\sqrt{|a_{01}|^2 a_{12}}$, and $\eta_{\text{I}0} = 0$: (a) 3D spatiotemporal evolution surface; (b) overhead density plot illustrating the trajectory deflection and phase shifts; (c) cross-sectional wave profiles before collision ($t = -0.8$), at exact collision ($t = 0.0$), and after collision ($t = 0.8$).}
	\label{fig:soliton_breather}
\end{figure}

To visually illustrate this elastic collision dynamics, we select the characteristic parameters $\alpha = 1$, $\beta = 7/5$, $k_0 = 2$, $\kappa = 2$, $\xi_{00} = 0$, $\eta_{R0} = -\ln\sqrt{|a_{01}|^2 a_{12}}$, and $\eta_{I0} = 0$, as depicted in Fig.~\ref{fig:soliton_breather}. Specifically, Fig.~\ref{fig:soliton_breather} (a) displays the three-dimensional spatiotemporal evolution of the hybrid wave field $U_{\mathrm{SB}}(x,t)$, where the fast left-moving bell-shaped soliton with velocity $v_0 = -16$ and asymptotic amplitude $\frac{3}{2}k_0^2 = 6$ obliquely overtakes the slower left-moving oscillatory breather packet with envelope velocity $v_{\mathrm{env}} = -0.608$. The overhead spatiotemporal density plot in Fig.~\ref{fig:soliton_breather} (b) clearly reveals the trajectory deflection (spatial phase shifts $\Delta\xi_0$ and $\Delta\eta_R$) as well as the internal crest dislocation ($\Delta\eta_I$) within the interaction core. Furthermore, the cross-sectional wave profiles at $t = -0.8$ (before collision), $t = 0.0$ (exact collision), and $t = 0.8$ (after collision) in Fig.~\ref{fig:soliton_breather} (c) confirm that both the seed soliton and the breather packet completely recover their asymptotic shapes and velocities after passing through each other.

\subsubsection{Interaction between a narrow soliton and a broad breathing wave packet}

Within the composite transformation framework~\eqref{eq:tau_SB} on the single-soliton seed background~\eqref{eq:seed_1sol}, a distinct multiscale wave regime emerges when the spatial localization rate $|\alpha|$ of the complex-conjugate spectral pair is chosen to be very small while preserving the nonsingular condition $1 < \frac{|\beta|}{|\alpha|} < \sqrt{3}$ and the scale separation $|\alpha| < |\beta| \ll |k_0|$. Under condition~\eqref{eq:breather_reg_cond}, the ratio between the characteristic envelope scale $L_{\text{R}} = |\alpha|^{-1}$ and the carrier wavelength $L_{\text{I}} = 2\pi/|\beta|$ is strictly bounded by $L_{\text{R}}/L_{\text{I}} = |\beta/\alpha|/(2\pi) < \sqrt{3}/(2\pi) \approx 0.276$, so that both $L_{\text{R}}$ and $L_{\text{I}}$ expand proportionally as $|\alpha|$ decreases and become much larger than the narrow soliton width $L_0 = |k_0|^{-1}$ ($L_{\text{I}} > L_{\text{R}} \gg L_0$). Across a wide spatial domain around the envelope center, the dressed complex-conjugate modes manifest as an extended, slowly modulated breathing wave packet interacting with the narrow seed soliton.

To symmetrize the wave amplitudes across the collision region, let us set $\delta_0 = \frac{1}{2}\ln|a_{01}|$ and $\varphi_{01} = \arg(a_{01})$, so that $a_{\text{R}} = |a_{01}|\cos\varphi_{01}$ and $a_{\text{I}} = |a_{01}|\sin\varphi_{01}$, choose the group parameter $\kappa = \frac{2}{\sqrt{a_{12}|a_{01}|}}$, and define the shifted soliton phase $\tilde{\xi}_0 = \xi_0 + 2\delta_0 = k_0(x + k_0^4 t) + \xi_{00} + \ln|a_{01}|$.

Factoring out the nonvanishing exponential gauge factor $4e^{\eta_{\text{R}}-\delta_0+\tilde{\xi}_0/2}$ from equation~\eqref{eq:tau_SB}, we obtain the equivalent hyperbolic-trigonometric composite tau-function
\begin{align}
\widehat{\tau}_{\text{SP}}(x,t) &= \cosh(\eta_{\text{R}})\cosh(\delta_0)\cosh\!\left(\frac{\tilde{\xi}_0}{2}\right) + \sinh(\eta_{\text{R}})\sinh(\delta_0)\sinh\!\left(\frac{\tilde{\xi}_0}{2}\right) \nonumber\\
&\quad + \frac{1}{\sqrt{a_{12}}}\left[\cos\!\left(\eta_{\text{I}} + \frac{\varphi_{01}}{2}\right)\cos\!\left(\frac{\varphi_{01}}{2}\right)\cosh\!\left(\frac{\tilde{\xi}_0}{2}\right) - \sin\!\left(\eta_{\text{I}} + \frac{\varphi_{01}}{2}\right)\sin\!\left(\frac{\varphi_{01}}{2}\right)\sinh\!\left(\frac{\tilde{\xi}_0}{2}\right)\right]. \label{eq:tau_SP_exact}
\end{align}
Substituting equation~\eqref{eq:tau_SP_exact} into equation~\eqref{eq:U_composite_general} yields the closed-form interaction solution between a single soliton and a broad breathing wave packet
\begin{equation}
U_{\text{SP}}(x,t) = 6\frac{\partial^2}{\partial x^2}\ln\widehat{\tau}_{\text{SP}}(x,t). \label{eq:U_SP}
\end{equation}

Because $\widehat{\tau}_{\text{SP}}(x,t) = \frac{1}{4}e^{-\eta_{\text{R}}+\delta_0-\tilde{\xi}_0/2}\tau_{\text{SB}}(x,t) > 0$ differs from $\tau_{\text{SB}}(x,t)$ only by an exponential of a linear phase, the solution $U_{\text{SP}}(x,t)$ in equation~\eqref{eq:U_SP} is an equivalent representation of $U_{\text{SB}}(x,t)$ in equation~\eqref{eq:U_composite_general} for this parameter choice and remains globally smooth for all $(x,t) \in \mathbb{R}^2$ under the condition $1 < \frac{|\beta|}{|\alpha|} < \sqrt{3}$. Physically, equation~\eqref{eq:U_SP} describes a fast-moving narrow soliton of velocity $v_0 = -k_0^4$ propagating across an extended oscillatory breathing wave packet: as the soliton traverses each carrier crest and trough of the broad packet, its peak amplitude undergoes periodic modulation, while inducing a permanent phase dislocation $\varphi_{01} = \arg(a_{01})$ between the upstream ($\tilde{\xi}_0 \to +\infty$) and downstream ($\tilde{\xi}_0 \to -\infty$) waves.

Specifically, in the far-field regime of the fast-moving seed soliton ($|\tilde{\xi}_0| \to \infty$) while keeping $(\eta_{\text{R}}, \eta_{\text{I}})$ finite across the broad breathing wave zone ($|\alpha| \ll |k_0|$), the composite tau-function~\eqref{eq:tau_SP_exact} factors asymptotically as
\[
\widehat{\tau}_{\text{SP}}(x,t) \sim \frac{1}{2}\mathrm{e}^{\pm\frac{\tilde{\xi}_0}{2}}\left[\cosh(\eta_{\text{R}} \pm \delta_0) + \frac{1}{\sqrt{a_{12}}}\cos\!\left(\eta_{\text{I}} + \frac{\varphi_{01} \pm \varphi_{01}}{2}\right)\right], \quad (\tilde{\xi}_0 \to \pm\infty),
\]
which directly confirms that the broad breathing wave packet retains its waveform after the passage of the soliton, experiencing only a uniform envelope shift $2\delta_0 = \ln|a_{01}|$ and an internal carrier phase jump $\varphi_{01} = \arg(a_{01})$.

\section{Algebraic Structure of the Finite Transformations}\label{sec6}

In Section~\ref{subsec:soliton_seed}, composite wave solutions were constructed by applying a two-fold transformation to a single-soliton seed that was itself generated by a preliminary one-fold transformation. In this section, we justify this iterative dressing procedure by establishing the Bianchi permutability theorem \cite{Satsuma1977,Hu1998,Schief1999} directly from the block-matrix structure of $M(\epsilon)$, and clarify the algebraic relation between our Lie group integration scheme and classical Darboux and Hirota formulations.

\subsection{Block-matrix factorization and Bianchi permutability}

Let $T_i(c_i\epsilon)$ denote the single-mode finite transformation operator generated by the $i$-th spectral pair $(\psi_i, \phi_i)$ at spectral parameter $\lambda_i$. Starting from a seed potential $u$ and two distinct spectral pairs $(\psi_1, \phi_1)$ and $(\psi_2, \phi_2)$ ($\lambda_1 \neq \pm\lambda_2$), the one-fold transformation $T_1(c_1\epsilon)$ in equation \eqref{eq:1fold_transform} maps the potential to
\begin{equation*}\label{eq:u_1step}
u^{[1]} = T_1(c_1\epsilon)u = u + 6\frac{\partial^2}{\partial x^2}\ln\Delta^{[1]}(\epsilon), \qquad \Delta^{[1]}(\epsilon) = 1 + \frac{c_1\epsilon}{6}f_1.
\end{equation*}
Simultaneously, setting $c_2 = 0$ in the two-fold equations \eqref{eq:F12_explicit} and \eqref{eq:Psi_2fold} shows that the action of $T_1(c_1\epsilon)$ dresses the second spectral pair $(\psi_2, \phi_2)$ and its auxiliary potential $f_2$ into
\begin{equation}\label{eq:psi2_1step}
\psi_2^{[1]} = \frac{\Delta^{[1]}(\epsilon)\psi_2 - \frac{c_1\epsilon}{6}(\phi_1 A - \psi_1 C)}{\Delta^{[1]}(\epsilon)}, \qquad
\phi_2^{[1]} = \frac{\Delta^{[1]}(\epsilon)\phi_2 - \frac{c_1\epsilon}{6}(\phi_1 B - \psi_1 D)}{\Delta^{[1]}(\epsilon)},
\end{equation}
and
\begin{equation}\label{eq:f2_1step}
f_2^{[1]} = \frac{\Delta^{[1]}(\epsilon)f_2 - \frac{c_1\epsilon}{6}\det(W)}{\Delta^{[1]}(\epsilon)}, \qquad \det(W) = AD - BC.
\end{equation}
Note that when $u = 0$ and $\lambda_1 = \lambda_0 = \frac{\mathrm{i}}{3\sqrt{3}}k_0^3$, equations \eqref{eq:psi2_1step}--\eqref{eq:f2_1step} recover the dressed eigenfunctions and bilinear potentials \eqref{eq:dressed_fj} on the single-soliton background.

If we now take $(u^{[1]}, \psi_2^{[1]}, \phi_2^{[1]}, f_2^{[1]})$ as the initial data and apply a second one-fold transformation $T_2(c_2\epsilon)$, the resulting tau-factor is $\Delta^{[2|1]}(\epsilon) = 1 + \frac{c_2\epsilon}{6}f_2^{[1]}$, and the twice-transformed potential becomes
\begin{equation*}\label{eq:u_12step}
u^{[1,2]} = T_2(c_2\epsilon)\circ T_1(c_1\epsilon)u = u^{[1]} + 6\frac{\partial^2}{\partial x^2}\ln\Delta^{[2|1]}(\epsilon) = u + 6\frac{\partial^2}{\partial x^2}\ln\left[\Delta^{[1]}(\epsilon)\Delta^{[2|1]}(\epsilon)\right].
\end{equation*}
From an algebraic standpoint, the product $\Delta^{[1]}(\epsilon)\Delta^{[2|1]}(\epsilon)$ corresponds directly to the Schur complement factorization of the $4\times 4$ block matrix $M(\epsilon)$ in equation \eqref{eq:M_2fold} \cite{Gilson2007}. Specifically, partitioning $M(\epsilon)$ into $2\times 2$ blocks with $M_{11} = \Delta^{[1]}(\epsilon)I_2$, $M_{12} = \frac{c_2\epsilon}{6}\Omega_{12}$, $M_{21} = \frac{c_1\epsilon}{6}\Omega_{21}$, and $M_{22} = \Delta^{[2]}(\epsilon)I_2$, and using the matrix identity $\Omega_{12}\Omega_{21} = \det(W)I_2$, the Schur complement of $M_{11}$ in $M(\epsilon)$ is a scalar multiple of the $2\times 2$ identity matrix
\begin{equation*}\label{eq:Schur_comp}
M_{22} - M_{21}M_{11}^{-1}M_{12} = \left[\left(1 + \frac{c_2\epsilon}{6}f_2\right) - \frac{c_1c_2\epsilon^2}{36\Delta^{[1]}(\epsilon)}\det(W)\right]I_2 = \Delta^{[2|1]}(\epsilon)I_2.
\end{equation*}
Taking the determinant of $M(\epsilon)$ via the block decomposition $\det M(\epsilon) = \det(M_{11})\det(M_{22} - M_{21}M_{11}^{-1}M_{12})$ and extracting  the polynomial branch of the square root of $\det M(\epsilon)$ normalized by $\Delta(0) = 1$, we obtain the exact multiplicative identity
\begin{equation*}\label{eq:Delta_factor}
\Delta(\epsilon) = \sqrt{\det M(\epsilon)} = \Delta^{[1]}(\epsilon)\Delta^{[2|1]}(\epsilon) = \left(1 + \frac{c_1\epsilon}{6}f_1\right)\left(1 + \frac{c_2\epsilon}{6}f_2\right) - \frac{c_1c_2\epsilon^2}{36}\det(W),
\end{equation*}
which coincides with the two-fold polynomial tau-function \eqref{eq:Delta_2fold}. Because $\det(W_{12}) = \det(W_{21})$, the same Schur complement reduction with respect to $M_{22}$ yields $\Delta(\epsilon) = \Delta^{[2]}(\epsilon)\Delta^{[1|2]}(\epsilon)$. Consequently, the one-fold transformation operators commute
\begin{equation*}\label{eq:Bianchi_2fold}
T_2(c_2\epsilon)\circ T_1(c_1\epsilon)u = T_1(c_1\epsilon)\circ T_2(c_2\epsilon)u = T_{1,2}(c_1\epsilon, c_2\epsilon)u.
\end{equation*}
For an arbitrary number of spectral modes $N$, repeated block Gaussian elimination on the $2N\times 2N$ matrix $M(\epsilon)$ in equation \eqref{eq:M_Nfold} shows that the $N$-fold transformation \eqref{eq:U_Nfold} decomposes into any ordered composition of $N$ single-mode transformations
\begin{equation*}\label{eq:Bianchi_Nfold}
T_{1,2,\dots,N}(c_1\epsilon, \dots, c_N\epsilon) = T_{\sigma(1)}(c_{\sigma(1)}\epsilon)\circ T_{\sigma(2)}(c_{\sigma(2)}\epsilon)\circ \cdots \circ T_{\sigma(N)}(c_{\sigma(N)}\epsilon),
\end{equation*}
where $(\sigma(1), \sigma(2), \dots, \sigma(N))$ is any permutation of $(1, 2, \dots, N)$. This Bianchi permutability property confirms that an $N$-fold transformation can be executed either simultaneously via the $2N\times 2N$ matrix $M(\epsilon)$ in equation \eqref{eq:M_Nfold} or sequentially by iterating lower-order transformations with dressed spectral data, as implemented in Section~\ref{subsec:soliton_seed}.

\subsection{Comparison with Darboux and Hirota formulations}

While the final potential formula $U(\epsilon) = u + 6(\ln\Delta(\epsilon))_{xx}$ in equation \eqref{eq:U_Nfold} shares the logarithmic derivative form of the Hirota bilinear transformation \cite{Hirota1989} and the Wronskian or Pfaffian representations of Darboux transformations \cite{Leble1993}, several structural features and advantages specific to the present Lie group formulation are worth noting:

First, in second-order self-adjoint spectral problems such as the KdV hierarchy, $N$-fold finite symmetry or Darboux transformations are governed by an $N\times N$ Cauchy-like matrix whose determinant directly gives the tau-function \cite{Lou2012}. For the SK equation \eqref{eq:SK}, the non-self-adjointness of the third-order operator $\partial_x^3 + u\partial_x - \lambda$ necessitates evolving both $\psi_i$ and $\phi_i$ simultaneously, doubling the dimension of the linear algebraic system to $2N\times 2N$ in equation \eqref{eq:M_Nfold}. 
However, owing to the underlying skew-symmetric structure $(K\mathcal{J})^{\mathsf{T}} = -K\mathcal{J}$ induced by the bilinear invariants in equation \eqref{eq:Omega_W_ij}, the $2N \times 2N$ determinant $\det M(\epsilon)$ naturally factorizes into the perfect square of a Pfaffian polynomial, $\det M(\epsilon) = \big[\operatorname{Pf}\big(S(\epsilon)\big)\big]^2 = \Delta^2(\epsilon)$, thereby reducing the effective degree of the polynomial tau-function $\Delta(\epsilon)$ in equation \eqref{eq:Delta_Nfold} with respect to $\epsilon$ from $2N$ back to $N$.

Second, the present approach provides a direct integration mechanism that requires neither bilinear operator identities nor perturbative series truncations. The classical Hirota bilinear method relies on dependent variable transformations, Hirota $D$-operator identities, and formal series truncations \cite{Hirota1989,Parker2001}, whereas classical Darboux and binary Darboux transformations for third-order spectral problems require designing matrix gauge operators and verifying high-order spatial and temporal compatibility conditions \cite{Leble1993,Oevel1993,Musette1998}. By contrast, our formulation starts directly from the infinitesimal Lie group generator and integrates the coupled matrix Riccati system \eqref{eq:N_Riccati} with respect to the group parameter $\epsilon$. The linearization of this autonomous flow naturally induces the exact $N$-th order nilpotent truncation of the polynomial tau-function $\Delta(\epsilon)$ in a purely algebraic and constructive manner.

Third, by incorporating the potential $u$, the spectral pairs $(\psi_i, \phi_i)$, and the bilinear auxiliary potentials $f_i$ into a unified prolonged vector field, our scheme achieves simultaneous closed-form dressing of both the potential field and the spectral functions. Solving the linear algebraic system $M(\epsilon)\bm{\Psi}(\epsilon) = \bm{\Psi}(0)$ yields not only the transformed potential \eqref{eq:U_Nfold}, but also explicit rational expressions for the evolved auxiliary potentials \eqref{eq:Fi_explicit} and Lax eigenfunctions \eqref{eq:Psi_Nfold_block} of arbitrary multiplicity $N$. As demonstrated in Section~\ref{subsec:soliton_seed}, this simultaneous dressing mechanism avoids solving variable-coefficient third-order differential equations and provides a convenient analytical tool for superposing higher-order localized waves onto nontrivial soliton or periodic backgrounds.

\section{Conclusion}\label{sec7}

We have constructed the nonlocal symmetries and explicit $N$-fold finite transformations for the fifth-order SK equation  from its third-order Lax pair and adjoint Lax pair. Under a bilinear spectral constraint, the cross-coupling variations between distinct spectral modes were closed without nonlocal integrals by introducing pairwise bilinear spectral invariants. This localized the $N$-mode symmetry generator on an extended jet space and led to a closed system of coupled matrix Riccati equations with respect to the group parameter. Integrating this initial value problem yielded explicit rational transformations for the auxiliary potentials and Lax eigenfunctions, together with a second-order logarithmic derivative transformation for the SK potential governed by the square root of the determinant of a $2N \times 2N$ block matrix.

Applied to the zero seed solution, the finite transformations systematically generate bell-shaped solitons, trigonometric periodic waves, $N$-soliton solutions, and globally regular breathers. Furthermore, utilizing the simultaneously transformed eigenfunctions and the Bianchi permutability of the transformation operators, we applied the two-fold transformation to a single-soliton seed background to obtain nonsingular composite solutions describing elastic soliton-breather collisions and soliton-broad breathing wave packet  interactions.

Throughout this paper, the spectral parameters were assumed to satisfy $\lambda_i \neq \pm \lambda_j$ ($i \neq j$) so that the bilinear cross-coupling invariants remain nonsingular. When two or more nonzero real soliton wave numbers coalesce ($k_i \to k_j \neq 0$), the corresponding soliton phase-shift coefficients $a_{ij}$ vanish quadratically.
By rescaling the symmetry constants and taking the confluent limit of the polynomial tau-function, one can systematically derive mixed rational-exponential multipole solitons and degenerate wave interactions. Moreover, the bilinear invariant closure developed here for the third-order non-self-adjoint spectral problem can be extended to construct multi-fold finite symmetry transformations for other higher-order integrable models, such as the Kaup-Kupershmidt equation \cite{Kaup1980} and the $(2+1)$-dimensional BKP equation \cite{Lou1997}.

\section*{Acknowledgements}
The work was sponsored by the National Natural Science Foundation of China (Nos. 12301315) and the Natural Science Foundation of Zhejiang Province (No. LMS25A010002).

\section*{Data Availability}
No datasets were generated or analyzed during the current study.

\section*{Declarations}
\textbf{Conflict of interest} The authors declare no conflict of interest.

\bibliographystyle{unsrt}
\bibliography{ref}

\end{document}